\documentclass[11pt]{article}
\usepackage[T1]{fontenc}
\usepackage{amsmath,amssymb,amsthm,mathrsfs,mathtools,xcolor}
\usepackage{booktabs,enumerate}
\usepackage[margin=1in]{geometry}
\usepackage{tikz}
\usetikzlibrary{arrows.meta,calc,decorations.markings,patterns}
\usepackage{float,needspace}
\usepackage{indentfirst}

\allowdisplaybreaks[1]

\usepackage[hidelinks]{hyperref}
\hypersetup{pdftitle={A Geometric Proof of Bulk-Edge Correspondence for Lattice Models of Two-Dimensional Chern Insulators},
  pdfauthor={Jiantong Hou and Hai Zhang},bookmarksdepth=2}

\theoremstyle{plain}
\newtheorem{theorem}{Theorem}[section]
\newtheorem{lemma}[theorem]{Lemma}
\newtheorem{proposition}[theorem]{Proposition}
\newtheorem{corollary}[theorem]{Corollary}
\theoremstyle{definition}
\newtheorem{definition}[theorem]{Definition}

\theoremstyle{remark}
\newtheorem{remark}[theorem]{Remark}
\newtheorem*{remark*}{Remark}

\newcommand{\C}{\mathbb{C}}
\newcommand{\R}{\mathbb{R}}
\newcommand{\Z}{\mathbb{Z}}
\newcommand{\T}{\mathbb{T}}
\newcommand{\M}{\mathbb{M}}
\newcommand{\BZ}{\mathbb{B}}
\newcommand{\tr}{\operatorname{tr}}
\newcommand{\sgn}{\operatorname{sgn}}
\newcommand{\spec}{\operatorname{spec}}
\newcommand{\ind}{\operatorname{ind}}
\newcommand{\wind}{\operatorname{wind}}
\newcommand{\rank}{\operatorname{rank}}
\newcommand{\SF}{\operatorname{SF}}
\newcommand{\Herm}{\operatorname{Herm}}
\newcommand{\diag}{\operatorname{diag}}
\newcommand{\GL}{\mathrm{GL}}
\newcommand{\Ran}{\operatorname{Ran}}

\definecolor{stableblue}{RGB}{30,86,135}
\definecolor{boundaryred}{RGB}{165,57,45}
\colorlet{paleblue}{blue!10}
\colorlet{palegold}{yellow!18}
\colorlet{gold}{yellow!65!orange}
\colorlet{muted}{black!55}

\title{A Geometric Proof of Bulk--Edge Correspondence
for Lattice Models of Two-Dimensional Chern Insulators}
\author{Jiantong Hou\thanks{Department of Mathematics, HKUST, Clear Water Bay, Kowloon, Hong Kong S.A.R., China.
Email: \texttt{jhouap@connect.ust.hk}.}
\and
Hai Zhang\thanks{Department of Mathematics, HKUST, Clear Water Bay, Kowloon, Hong Kong S.A.R., China. Email: \texttt{haizhang@ust.hk}.}}
\date{}

\begin{document}

\maketitle

\begin{abstract}
We give a geometric proof of bulk--edge correspondence for two-dimensional
periodic Chern insulators. Using a linear matrix pencil, we construct the
bundle of decaying bulk solutions over the torus parametrized by the boundary
momentum and a complex energy contour, even when the hopping matrix is
singular and its rank varies with momentum. A linear-pencil construction that
requires no invertibility of the leading coefficient identifies the first
Chern number of the resulting spectral bundle with a winding integral of a
differential three-form.
Applying it both to the Bloch energy pencil and to the companion pencil
equates the Chern number of this stable bundle with that of the occupied Bloch
bands. On the edge side, the boundary condition defines a global section of
the dual determinant line whose zeros are precisely the edge states at the
Fermi level.
A local factorization yields the eigenvalue multiplicity and the local
spectral-flow index at each isolated crossing, without simplicity or
transversality assumptions. The Poincar\'e--Hopf theorem, together with a
small boundary perturbation and homotopy invariance, gives the global
equality for arbitrary crossing sets. The method extends to finite-range
hopping via supercell grouping, to interfaces (including modes supported
entirely on the interface strip), and, by uniform approximation, to
continuous bulk symbols with compact self-adjoint boundary perturbations. We
illustrate the construction in the Qi--Wu--Zhang model and a perturbed version
with varying hopping rank.
\end{abstract}

\begin{center}
\begin{minipage}{0.86\textwidth}
\end{minipage}
\end{center}

\setcounter{tocdepth}{1}
\tableofcontents

\section{Introduction}

Topological insulators are gapped quantum systems whose phases are
distinguished by bulk topological invariants rather than by local order
parameters. A hallmark of these systems is the bulk--edge correspondence:
when two topologically distinct phases meet, or when a nontrivial phase is
truncated to a half-space, the bulk invariant enforces protected conducting
states localized along the interface or boundary. In two dimensions without
time-reversal symmetry, the simplest examples are Chern insulators, classified
by the first Chern number of their occupied Bloch bands.

In the single-particle setting of a periodic lattice model for a Chern
insulator, bulk--edge correspondence asserts that the first Chern number
\(C_{\mathrm{bulk}}\) of the occupied bands equals the spectral flow of the
half-space Hamiltonian across a Fermi level \(E_F\) in a bulk gap. A nonzero
\(C_{\mathrm{bulk}}\) therefore implies a net imbalance of chiral edge modes.

A vanishing spectral flow, however, does not imply the absence of edge
states at the Fermi level. Simple upward and downward crossings contribute
\(+1\) and \(-1\), respectively, and may cancel. More generally, several
branches of the edge dispersion may meet the Fermi level at the same
boundary momentum, possibly with vanishing velocities. A branch may even
coincide with the Fermi level over an interval of momenta. While the bulk
Chern number remains unchanged under variations of the boundary potential,
the edge spectrum may change considerably.
For a given boundary condition, at which momenta do edge states occur at
the Fermi level? How many linearly independent edge states are there at
each such momentum? How much does each isolated crossing contribute to
the spectral flow?

These questions motivate us to revisit the geometric approach to bulk--edge
correspondence introduced by Graf and Porta~\cite{GrafPorta2013}, together with
its index-theoretic extension to singular hopping by Hayashi~\cite{Hayashi2017}.
Our goal is to give a direct geometric framework that holds for general
multiband models without assuming invertible
hopping matrices or generic crossings at the Fermi level, and that retains the local
spectral information of the unperturbed Hamiltonian.

In this paper, we construct a vector bundle of decaying bulk solutions over
a momentum--energy torus, even when the hopping matrix is singular and its rank
varies with momentum, and prove that its first Chern number agrees with
\(C_{\mathrm{bulk}}\). From the boundary condition we obtain a global
section of an associated line bundle whose zeros locate precisely the edge
states at the Fermi level. Its vanishing order in energy equals the eigenvalue
multiplicity, and its winding number around each isolated crossing equals
minus the local spectral flow. Together these recover the global bulk--edge
correspondence for arbitrary crossing sets, and the construction extends to
finite-range hopping, to interfaces (including modes supported entirely on the
interface strip), and, at the level of the global index, to continuous bulk
symbols with compact self-adjoint boundary perturbations.

\subsection{Problem setting and main result}
Consider a tight-binding lattice model on \(\Z^2\) with \(N\) internal orbitals
per unit cell, translation-invariant along the \(x\)-direction. After partial
Fourier transformation in \(x\), the boundary momentum
\(k_x\in\T:=\R/(2\pi\Z)\) is a conserved parameter. Write
\(\Z_+:=\{1,2,\dots\}\), let \(A^\dagger\) denote the Hermitian adjoint of a
matrix or operator \(A\), let \(I_m\) be the \(m\times m\) identity matrix, and
let \(\Herm(m)\) denote the space of Hermitian \(m\times m\) matrices. Let
\(H_0(k_x),B(k_x)\in\Herm(N)\) and \(V(k_x)\in\C^{N\times N}\) be smooth
\(2\pi\)-periodic matrix families. We impose no invertibility condition on
\(V(k_x)\), whose rank may vary with \(k_x\). On \(\ell^2(\Z;\C^N)\) and
\(\mathscr{H}_+:=\ell^2(\Z_+;\C^N)\), the bulk Hamiltonian \(\widehat{H}(k_x)\)
and half-space Hamiltonian \(\widehat{H}_+(k_x)\) act on sequences
\(\Psi=(\boldsymbol{\psi}_n)\) for \(n\in\Z\) and \(n\in\Z_+\), respectively, by
\begin{equation}
  (\widehat{H}(k_x)\Psi)_n
  = V(k_x)^\dagger\boldsymbol{\psi}_{n-1}
    + H_0(k_x)\boldsymbol{\psi}_n
    + V(k_x)\boldsymbol{\psi}_{n+1},
  \qquad n\in\Z,
  \label{eq:intro-bulk}
\end{equation}
and
\begin{equation}
  (\widehat{H}_+(k_x)\Psi)_n =
  \begin{cases}
    \bigl(H_0(k_x)+B(k_x)\bigr)\boldsymbol{\psi}_1
      + V(k_x)\boldsymbol{\psi}_2, & n=1,\\[2pt]
    V(k_x)^\dagger\boldsymbol{\psi}_{n-1}
      + H_0(k_x)\boldsymbol{\psi}_n
      + V(k_x)\boldsymbol{\psi}_{n+1}, & n\ge 2,
  \end{cases}
  \label{eq:intro-halfspace}
\end{equation}
where \(B(k_x)\) is a first-layer boundary potential (\(B=0\) gives the
hard-wall termination, and for Hermitian \(V\) the choice \(B=V^\dagger\)
implements the discrete Neumann condition). Writing \(\T_{k_x}\) and \(\T_{k_y}\) for copies of
\(\T\) parametrized by \(k_x\) and \(k_y\), respectively, the bulk Bloch
Hamiltonian on the Brillouin zone \(\BZ:=\T_{k_x}\times\T_{k_y}\) is
\begin{equation}
  H(k_x,k_y)
  = V(k_x)^\dagger e^{ik_y} + H_0(k_x) + V(k_x)e^{-ik_y},
  \qquad (k_x,k_y)\in\BZ.
  \label{eq:intro-bloch}
\end{equation}
Denote by \(\spec(\cdot)\) the spectrum and by \(\Ran(\cdot)\) the range of an
operator or matrix. Assume \(E_F\in\R\) lies in a common bulk spectral gap,
i.e., an open interval \(I\ni E_F\) satisfying
\(I\cap\bigcup_{(k_x,k_y)\in\BZ}\spec H(k_x,k_y)=\varnothing\). Then the
occupied spectral projection \(P(k_x,k_y):=\mathbf{1}_{(-\infty,E_F)}(H(k_x,k_y))\)
is smooth of constant rank. Its range defines the occupied Bloch bundle
over \(\BZ\), with Chern number \(C_{\mathrm{bulk}}:=c_1(\Ran P)\).
On the edge, \(\widehat{H}_+(k_x)-E_F\) is a smooth loop of
bounded self-adjoint Fredholm operators with spectral flow
\(\SF(\widehat{H}_+(\cdot)-E_F)\in\Z\) (Section~\ref{sec:spectral-flow}).

An edge state is a decaying solution of the bulk difference equation \eqref{eq:intro-bulk} for \(n\ge 2\) that also
satisfies the first-layer equation in \eqref{eq:intro-halfspace}.
At fixed \(k_x\) and energy \(E\)
outside the bulk spectrum, the decaying solutions determine an
\(N\)-dimensional space of initial pairs
\((\boldsymbol{\psi}_2,\boldsymbol{\psi}_1)^{\mathrm T}\),
on which the first-layer boundary condition acts as a linear map.
In any local basis,
an edge state exists exactly when the resulting square matrix has zero
determinant.
As \((k_x,E)\) varies on a torus we define below, these determinants fit together into a
section of a line bundle.

\begin{figure}[htbp]
\centering
\begin{tikzpicture}[x=1cm,y=1cm,font=\small,
  axis/.style={-{Latex[length=1.6mm]},muted,line width=.5pt}]
  \begin{scope}[shift={(-3.9,0)}]
    \node[anchor=west] at (-3.0,2.05) {(a) Energy contour \(\Gamma_E\)};
    \draw[axis] (-3.0,0)--(2.95,0);
    \draw[axis] (0,-1.55)--(0,1.55);
    \node[anchor=south east] at (2.95,0.14) {\(\operatorname{Re}E\)};
    \node[anchor=west] at (0.08,1.48) {\(\operatorname{Im}E\)};
    \draw[stableblue,line width=3.2pt] (-1.75,0)--(-1.15,0);
    \draw[stableblue,line width=3.2pt] (-0.85,0)--(-0.15,0);
    \draw[muted,line width=3.2pt] (1.35,0)--(2.45,0);
    \draw[boundaryred,line width=.9pt] (-0.7,0) circle [radius=1.4];
    \draw[boundaryred,line width=.9pt,-{Latex[length=2mm]}]
      ([shift=(-22:1.4)]-0.7,0) arc[start angle=-22,end angle=22,radius=1.4];
    \node[text=boundaryred,anchor=south east] at (-1.75,1.05) {\(\Gamma_E\)};
    \fill (-2.1,0) circle [radius=1.8pt];
    \fill (0.7,0) circle [radius=1.8pt];
    \node[anchor=south east] at (-2.12,0.08) {\(E_-\)};
    \node[anchor=south west] at (0.74,0.08) {\(E_F\)};
    \node[text=stableblue,anchor=south] at (-0.95,0.14) {occupied};
    \node[text=muted,anchor=north] at (1.9,-0.18) {unoccupied};
  \end{scope}
  \begin{scope}[shift={(3.75,0)}]
    \node[anchor=west] at (-2.55,2.05) {(b) Parameter torus \(\M=\T_{k_x}\times\Gamma_E\)};
    \fill[paleblue!45] (-2.0,-1.05) rectangle (2.1,1.05);
    \draw[gray,thin] (-2.0,-1.05) rectangle (2.1,1.05);
    \draw[axis] (-2.0,-1.4)--(2.55,-1.4) node[right] {\(k_x\)};
    \node[below] at (-2.0,-1.4) {\(-\pi\)};
    \node[below] at (2.1,-1.4) {\(\pi\)};
    \draw[axis] (-2.4,-1.05)--(-2.4,1.32) node[above] {\(t\)};
    \draw[boundaryred,thick] (-2.0,0)--(2.1,0);
    \node[boundaryred,above] at (0.05,0.12) {Fermi level \(E(t)=E_F\)};
    \fill[boundaryred] (-0.95,0) circle [radius=2.1pt]
      node[below=3pt,font=\footnotesize] {\(k_{F,1}\)};
    \fill[boundaryred] (1.05,0) circle [radius=2.1pt]
      node[below=3pt,font=\footnotesize] {\(k_{F,2}\)};
    \draw[-{Latex[length=1.8mm]},stableblue,thick] (-2.0,-0.8)--(-2.0,-0.25);
    \draw[-{Latex[length=1.8mm]},stableblue,thick] (2.1,-0.8)--(2.1,-0.25);
    \draw[-{Latex[length=1.8mm]},stableblue,thick] (-0.25,1.05)--(0.35,1.05);
    \draw[-{Latex[length=1.8mm]},stableblue,thick] (-0.25,-1.05)--(0.35,-1.05);
  \end{scope}
\end{tikzpicture}
\par\vspace{8pt}
\begin{tikzpicture}[x=1cm,y=1cm,font=\small,
  quantity/.style={draw=stableblue!60,fill=paleblue!60,
    rounded corners=2pt,line width=.65pt,minimum height=8.5mm,
    minimum width=20mm,inner sep=4pt},
  implication/.style={-{Latex[length=2mm]},stableblue,line width=.8pt}]
  \node[quantity] (bulk) at (-6.0,0) {\(C_{\mathrm{bulk}}\)};
  \node[quantity,minimum width=21mm] (stable) at (-0.1,0) {\(c_1(\mathcal{V}_<)\)};
  \node[quantity,minimum width=31mm] (edge) at (5.6,0) {\(\SF(\widehat{H}_+(\cdot)-E_F)\)};
  \draw[implication] (bulk.east) --
    node[midway,above=2pt,font=\footnotesize] {Linear Pencil Proposition}
    node[midway,below=3pt,font=\footnotesize] {Section~\ref{sec:pencil-chern}}
    (stable.west);
  \draw[implication] (stable.east) --
    node[midway,above=2pt,font=\footnotesize] {Boundary Section}
    node[midway,below=3pt,font=\footnotesize] {Section~\ref{sec:boundary-proof}}
    (edge.west);
\end{tikzpicture}
\caption{(a) The contour encloses the occupied bands and crosses the real
axis upward at \(E_F\). (b) Identifying opposite sides gives \(\M\).
The marked points illustrate zeros of the boundary section at the Fermi
level. The diagram below the panels shows how the stable bundle connects
the two indices.}
\label{fig:intro-contour-roadmap}
\end{figure}
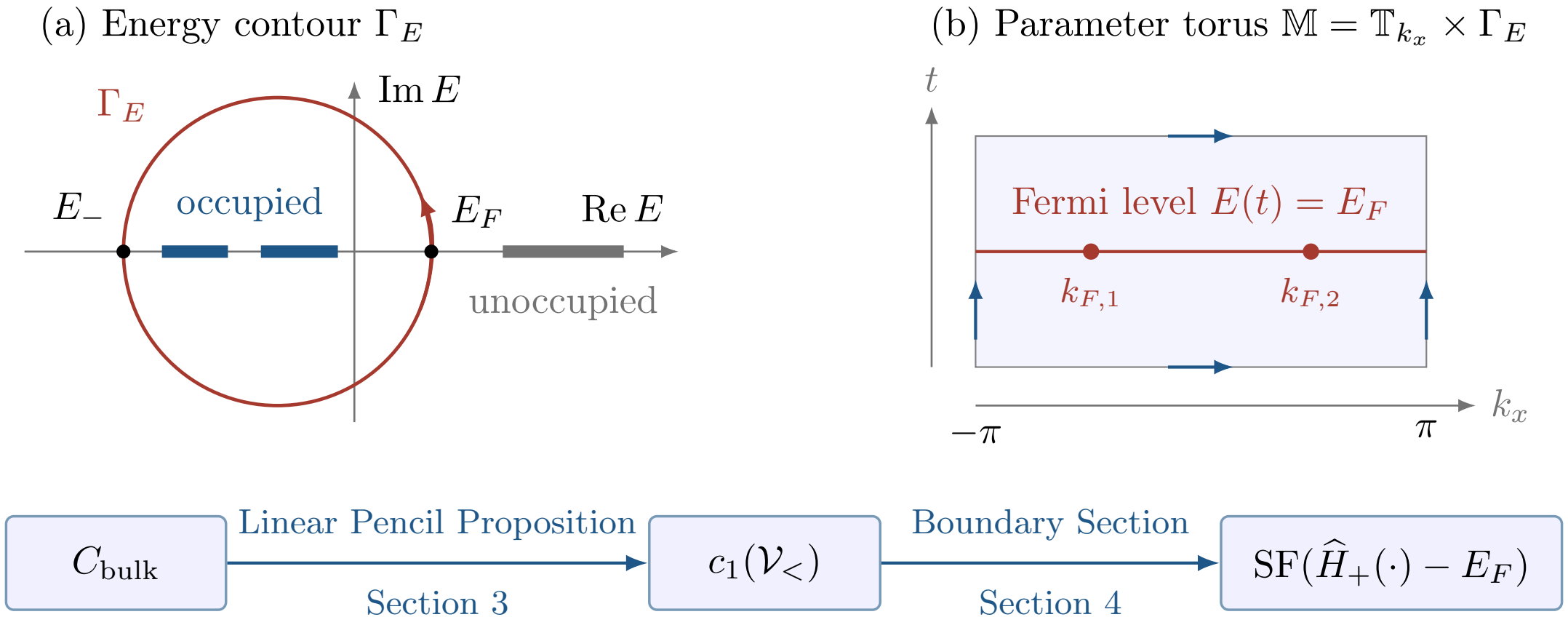

Following Graf and Porta \cite{GrafPorta2013}, we introduce complex energy for
the same reason as in the Riesz formula for the occupied projection. A contour
in the complex plane can enclose all occupied bands while avoiding the bulk
spectrum. Choose \(E_-<E_F\) strictly below the spectra of all the half-space
operators \(\widehat H_+(k_x)\), and let \(\Gamma_E\) be the counterclockwise
circle with diameter \([E_-,E_F]\). Write \(E(t)=c+Re^{it}\), where
\(c=(E_-+E_F)/2\) and \(R=(E_F-E_-)/2\), so \(E(0)=E_F\).
Together with the boundary momentum this circle gives
a closed surface \(\M:=\T_{k_x}\times\Gamma_E\) on which we can compute
the Chern number of the bundle of decaying solutions
(Figure~\ref{fig:intro-contour-roadmap}). By self-adjointness and the
choice of \(E_-\), the half-space spectrum can meet \(\Gamma_E\) only
at \(E_F\).

To describe the decaying solutions, group the wave-function amplitudes
on two adjacent layers into
\(\boldsymbol\Psi_n=(\boldsymbol\psi_{n+1},\boldsymbol\psi_n)^{\mathrm T}\).
The bulk difference equation becomes \(\mathbb V\boldsymbol\Psi_{n+1}
=\mathbb A\boldsymbol\Psi_n\). An exponential solution
\(\boldsymbol\Psi_n=\lambda^{n-1}\boldsymbol\xi\) therefore satisfies
\((\lambda\mathbb V-\mathbb A)\boldsymbol\xi=0\). This formulation avoids
inverting \(V(k_x)\). For \(p=(k_x,E)\in\M\), the companion pencil is
\begin{equation}
  \begin{gathered}
    \mathbb{S}(p,\lambda) := \lambda\mathbb{V}(k_x)-\mathbb{A}(p),\\
    \mathbb{V}(k_x):=\begin{pmatrix}V(k_x)&0\\0&I_N\end{pmatrix},
    \qquad
    \mathbb{A}(p):=\begin{pmatrix}EI_N-H_0(k_x)&-V(k_x)^\dagger\\I_N&0\end{pmatrix}.
  \end{gathered}
  \label{eq:intro-pencil}
\end{equation}
To select the generalized modes with \(|\lambda|<1\), we use the
contour projection
\begin{equation}
  \Pi_<(p)
  := \frac{1}{2\pi i}\oint_{|\lambda|=1}
     \mathbb{S}(p,\lambda)^{-1}\mathbb{V}(k_x)\,d\lambda.
  \label{eq:intro-proj}
\end{equation}

The contour projection selects exactly the initial pairs described above.
We call its range the \emph{stable bundle}.
The same projection defines the stable fibers on the larger domain
\[
  \mathcal D=\{(k_x,E)\in\T\times\C:E\notin\Sigma_{\mathrm{bulk}}(k_x)\},
  \qquad
  \Sigma_{\mathrm{bulk}}(k_x)=\bigcup_{k_y\in\T}\spec H(k_x,k_y).
\]
For an isolated zero \(p_0=(k_0,E_F)\) of a smooth section \(s\) of a complex
line bundle over \(\M\), the \emph{local index} \(\ind_{p_0}(s)\in\Z\) is the
winding number of its coefficient function in any local nonvanishing frame
around a small positively oriented loop isolating \(p_0\), with product
orientation \((k_x,t)\) on \(\M\) (Section~\ref{subsec:conventions}).
At an isolated crossing \(k_0\), the \emph{local spectral flow} \(\SF_{\mathrm{loc}}(\widehat H_+(\cdot)-E_F;\,k_0)\in\Z\)
is the net number of eigenvalues crossing \(E_F\) upward (counted with
multiplicity) across a small momentum interval isolating \(k_0\)
(Section~\ref{sec:spectral-flow}).

\begin{theorem}[Half-space bulk--edge correspondence]
\label{thm:main}
Suppose \(H_0,B,V\) in \eqref{eq:intro-bulk}--\eqref{eq:intro-bloch} are
smooth and periodic, with \(H_0,B\) Hermitian. Let \(E_F\) lie in a common
bulk gap \(I\).
\begin{enumerate}[\rm(a)]
  \item \emph{Global equality.}
  The projection \(\Pi_<\) in \eqref{eq:intro-proj} defines a smooth
  rank-\(N\) bundle \(\mathcal V_<:=\Ran\Pi_<\) over \(\M\). Its fibers
  consist of the initial pairs \((\boldsymbol{\psi}_2,\boldsymbol{\psi}_1)^{\mathrm T}\) of square-summable sequences satisfying
  the bulk difference equation for \(n\ge 2\).
  With orientation \(dk_x\wedge dk_y\) on \(\BZ\) and upward crossings
  counted positively,
  \begin{equation}
    C_{\mathrm{bulk}}=c_1(\mathcal V_<)
    =\SF\bigl(\widehat H_+(\cdot)-E_F\bigr).
    \label{eq:main-bec}
  \end{equation}
  \Needspace{9\baselineskip}
  \item \emph{Spectrum and multiplicity.}
  The boundary equation defines a smooth section \(s\) of
  \((\det\mathcal V_<)^*\). Its zero set is
  \[
    Z(s):=\{p\in\M:s(p)=0\}
    =\{(k_x,E_F):E_F\in\spec\widehat H_+(k_x)\}.
  \]
  At fixed \(k_x\),
  the fibers depend holomorphically on \(E\) throughout the corresponding
  slice of \(\mathcal D\). For any real eigenvalue
  \(E_0\in\R\setminus\Sigma_{\mathrm{bulk}}(k_x)\) of
  \(\widehat H_+(k_x)\) and any local holomorphic frame~\(\Phi\), the
  determinant \(\phi_\Phi=\det\Theta_\Phi\), where \(\Theta_\Phi\) is
  the boundary matrix for the first-layer equation in the frame~\(\Phi\)
  (see~\eqref{eq:local-det}), vanishes at \(E_0\) to order
  \(\dim\ker(\widehat H_+(k_x)-E_0)\).
  \item \emph{Local index.}
  At every isolated zero \(p_0=(k_0,E_F)\) of \(s\), with the conventions of Sections~\ref{subsec:conventions} and~\ref{sec:spectral-flow},
  \[
    \ind_{p_0}(s)=-\SF_{\mathrm{loc}}
      \bigl(\widehat H_+(\cdot)-E_F;\,k_0\bigr).
  \]
  At a simple crossing this index is \(-\sgn v_F\), where
  \(v_F\) is the slope of the edge energy at \(k_0\).
\end{enumerate}
The global equality holds even when \(Z(s)\) is not discrete.
\end{theorem}

At fixed momentum, the order of vanishing in \(E\) gives the dimension
of the edge eigenspace even for a flat dispersion branch. At an isolated crossing,
the local index gives minus the local spectral flow, regardless of multiplicity.

The proof of Theorem~\ref{thm:main}\textup{(a)} rests on a linear-pencil observation (Proposition~\ref{prop:linear-pencil}) for smooth
families of regular pencils invertible on the unit circle. Applying the same
unit-circle normalization and spectral splitting to the energy pencil
\(EI_N-H\) and to the companion pencil \(\mathbb S\)
constructs \(\mathcal V_<\) even when \(\rank V(k_x)\) varies with \(k_x\),
and equates \(c_1(\mathcal V_<)\) with \(C_{\mathrm{bulk}}\) via the integral
of the three-form \(\omega_3\) in \eqref{eq:omega3}. The boundary equation
then defines a global determinant section \(s\) of \((\det\mathcal V_<)^*\)
whose local factorization gives parts~\textup{(b)} and~\textup{(c)}.

For smooth finite-range hopping and a smooth boundary term on a finite strip,
grouping layers into supercells preserves all three conclusions.
For continuous Hermitian bulk symbols and norm-continuous compact
self-adjoint boundary perturbations, we extend the equality between
spectral flow and the bulk Chern number by uniform approximation
(Section~\ref{sec:finite-range}).

For an interface between two gapped media with bulk Chern numbers
\(C_-\) and \(C_+\), decoupling gives the spectral flow \(C_+-C_-\)
(Corollary~\ref{cor:interface-sf}). Keeping the interface amplitudes in
an augmented determinant section also yields the local multiplicity
and index formulas for the coupled system, including defect modes compactly
supported on the interface strip (Theorem~\ref{thm:interface}).

\subsection{Relation to earlier work}
The physical picture of chiral boundary transport goes back to Laughlin's
flux-insertion argument \cite{Laughlin1981} and Halperin's analysis of edge
states \cite{Halperin1982}. Thouless, Kohmoto, Nightingale, and den~Nijs
\cite{TKNN} and Kohmoto \cite{Kohmoto1985} identified the quantized Hall
conductance with the first Chern number, and Hatsugai
\cite{Hatsugai1993,Hatsugai1993b} related it to the winding of edge states on
the Riemann surface of the Bloch function.

Rigorous proofs of bulk--edge and bulk--interface correspondences have since
been developed across Toeplitz extensions and cyclic cohomology
\cite{SchulzBaldesKellendonkRichter2000,KellendonkRichterSchulzBaldes2002}
(building on the noncommutative-geometry bulk index
\cite{BellissardvanElstSchulzBaldes1994}), locality-based conductance
arguments including mobility gaps \cite{ElbauGraf2002,ElgartGrafSchenker2005},
\(K\)-theoretic, coarse-geometric, and index-theoretic methods
\cite{KellendonkSchulzBaldes2004a,BourneCareyRennie2015,BourneKellendonkRennie2017,ProdanSchulzBaldes2016,Kubota2017,Braverman2019,Hayashi2017},
interface and domain-wall formulations
\cite{KotaniSchulzBaldesVillegasBlas2014,Bal2019,Drouot2021}, and scattering
theory \cite{GrafPorta2013,SchulzBaldesToniolo2021}; related heuristic and physical
derivations use Green functions, scattering matrices, and generalized index
theorems
\cite{EssinGurarie2011,Gurarie2011,FulgaHasslerAkhmerov2012,FukuiEtAl2012}.

Our construction follows the geometric strategy of Graf and Porta
\cite{GrafPorta2013}, who, for nearest-neighbor models with invertible
hopping, introduced the torus of boundary momentum times a complex energy
loop, the bundle of decaying solutions over it, and the characterization
of edge eigenvalues as zeros of a determinant
\cite[Lemma~5.5]{GrafPorta2013}. They proved the correspondence for both
Chern and time-reversal-invariant (type~A and~AII) insulators under generic
crossing assumptions. In closely related work,
Hayashi \cite{Hayashi2017} treats two-dimensional type~A and type~AII
insulators via a family index of Toeplitz operators and cobordism
invariance of the index, without assuming invertible hopping.
In the integer quantum Hall case, both approaches relate the spectral
flow to the bulk Chern number through the first Chern number of the
bundle of decaying solutions. The global equality \eqref{eq:main-bec} is already known, including for
singular hopping \cite{Hayashi2017} (see also
\cite{Braverman2019,ProdanSchulzBaldes2016} for the Toeplitz and
index-theoretic background to Corollary~\ref{cor:infinite-range}). Here we
recover \eqref{eq:main-bec} without \(K\)-theory, noncommutative geometry, or
cobordism invariance of the family index, while also establishing the local
statements in Theorem~\ref{thm:main}\textup{(b)--(c)} and their interface
counterparts in Theorem~\ref{thm:interface}. Four features distinguish our
construction:
\begin{enumerate}[\rm(1)]
  \item \emph{Explicit stable bundle for singular and varying-rank hopping.}
  Whereas \cite{GrafPorta2013} builds the decaying-solution bundle from a
  transfer matrix (requiring invertible hopping), \cite{Hayashi2017} defines
  it as the kernel of a Fredholm family, and
  \cite{DwivediChua2016,SchulzBaldes2022} develop reduced transfer matrices
  (see also \cite{Shapiro2020} for few-band models including a singular
  two-band case), we apply the classical contour projection
  \cite{GohbergLancasterRodman2009} directly to the unmodified companion
  pencil \eqref{eq:intro-pencil}. This yields a smooth rank-\(N\) bundle
  \(\mathcal V_<\subset\M\times\C^{2N}\) even where \(\rank V(k_x)\) changes,
  with no inversion, constant-rank reduction, compatibility assumption, or
  perturbation, together with an explicit reconstruction of the exponentially decaying solutions and a
  global boundary section \(s\) of \((\det\mathcal V_<)^*\).

  \item \emph{Local factorization, multiplicity, and spectral flow.}
  In contrast to generic-crossing analyses \cite{GrafPorta2013}, local
  index-theoretic arguments \cite{Hayashi2017}, symplectic Lagrangian
  intersections for invertible hopping \cite{AvilaSchulzBaldesVillegasBlas2013},
  and formulas for transverse (nonzero-velocity) crossings via Toeplitz algebra
  \cite{ZhouWan2024} (see also \cite{AlaseCobaneraOrtizViola2017} for
  boundary matrices and \cite{AlexanderGardnerJones1990} for the Evans
  function analogy), Lemma~\ref{lem:local-factorization} factors the boundary
  matrix locally as \((EI_r-H_{\mathrm{eff}}(k_x))\oplus I_{N-r}\)
  up to invertible factors, where \(H_{\mathrm{eff}}(k_x)\) is the matrix of
  \(\widehat H_+(k_x)\) restricted to the subspace spanned by the
  edge modes that are \(r\)-fold degenerate at \(k_x=k_0\). Thus the boundary determinant is
  locally a nonvanishing multiple of \(\det(EI_r-H_{\mathrm{eff}}(k_x))\),
  giving the edge dispersion, exact energy multiplicities, and
  the local index \(\ind_{p_0}(s)=-\SF_{\mathrm{loc}}\) at every isolated crossing
  with no simplicity or transversality assumption.

  \item \emph{Unified linear-pencil comparison of Chern numbers.}
  Rather than using analytic continuation on the complex Bloch variety
  \cite{GrafPorta2013}, cobordism invariance \cite{Hayashi2017}, or Bott
  periodicity via Quot schemes \cite{Natori2024},
  Proposition~\ref{prop:linear-pencil} treats arbitrary smooth families of
  regular (not necessarily Hermitian) pencils \(S(x,z)=zW(x)-A(x)\) invertible
  on \(|z|=1\) via a linear homotopy from \(K=S(x,1)^{-1}W(x)\) to its
  spectral projection \(P\). This identifies \(c_1(\Ran P)\) directly with
  the normalized integral \((2\pi i)^{-2}\int_{X\times S^1}\omega_3(S^{-1})\),
  where \(\omega_3(F)=\frac{1}{6}\tr((F\,dF^{-1})^{\wedge 3})\) is defined in
  \eqref{eq:omega3}, recovering the Green-function invariant
  \cite{IshikawaMatsuyama1986,Volovik1988,Gurarie2011} from the energy pencil
  and equating it with \(c_1(\mathcal V_<)\) from the companion pencil via a
  Schur factorization (Proposition~\ref{prop:stable-equals-bulk}).

  \item \emph{Local interface correspondence with modes supported on the interface.}
  Extending decoupling arguments for global interface invariants
  \cite{KotaniSchulzBaldesVillegasBlas2014,Bal2019,Drouot2021}
  (Corollary~\ref{cor:interface-sf}), we fold the two media and retain the
  amplitudes on the interface strip as a trivial summand of the stable bundle. This
  avoids eliminating the interface block by a singular Schur complement and
  preserves the multiplicity and local index formulas for modes supported
  entirely on the strip (Theorem~\ref{thm:interface}).
\end{enumerate}

\subsection{Organization}
The geometric core of the proof only uses finite-dimensional linear algebra,
Riesz functional calculus, and elementary differential
topology. Section~\ref{sec:prelim} recalls the Fredholm criterion for
block Toeplitz operators and the properties of spectral flow used below.
Sections~\ref{sec:pencil-chern} and~\ref{sec:boundary-proof} prove
Theorem~\ref{thm:main} in two steps, first comparing the bulk and stable
bundles and then relating the boundary section to spectral flow.
Sections~\ref{sec:finite-range} and~\ref{sec:interface} treat longer-range
hopping, continuous symbols, and interfaces. Section~\ref{sec:qwz-example}
illustrates our construction in the Qi--Wu--Zhang model and a perturbed
version with varying hopping rank. Readers may follow this example in
Section~\ref{sec:qwz-example} alongside Sections~\ref{sec:pencil-chern}
and~\ref{sec:boundary-proof}. Section~\ref{sec:concluding} discusses
the scope of the method.

\section{Preliminaries}
\label{sec:prelim}

Table~\ref{tab:objects} lists the main objects in the half-space construction.

\begin{table}[htbp]
\centering
\small
\caption{From decaying solutions to the boundary determinant.}
\label{tab:objects}
\renewcommand{\arraystretch}{1.15}
\begin{tabular}{@{}lll@{}}
\toprule
Object & Role & Definition \\
\midrule
\(\mathbb S\) & Companion pencil for the bulk difference equation & \eqref{eq:intro-pencil}\\
\(\Pi_<\) & Projection onto initial pairs of decaying solutions & \eqref{eq:intro-proj}\\
\(\mathcal V_<=\Ran\Pi_<\) & Stable bundle & Proposition~\ref{prop:stable-equals-bulk}\\
\(U\) & Reconstructs the decaying solution & Proposition~\ref{prop:stable-equals-bulk}\\
\(\mathcal{B}\) & Evaluates the first-layer boundary condition on \((\boldsymbol{\psi}_2,\boldsymbol{\psi}_1)^{\mathrm{T}}\) & Section~\ref{subsec:boundary-map}\\
\(\mathcal L=(\det\mathcal V_<)^*\) & Dual determinant line of the stable bundle & \eqref{eq:det-line}\\
\(s=\det\mathcal{B}\) & Global section of \(\mathcal L\) & Section~\ref{subsec:boundary-map}\\
\(\Theta_\Phi=\mathcal{B}\Phi\) & Square boundary matrix in the frame \(\Phi\) & \eqref{eq:local-det}\\
\(\phi_\Phi=\det\Theta_\Phi\) & Local representative of \(s\) & Section~\ref{subsec:boundary-map}\\
\bottomrule
\end{tabular}
\end{table}

\subsection{Conventions, Chern numbers, and local indices}
\label{subsec:conventions}

Table~\ref{tab:conventions} summarizes the sign conventions used below.
\begin{itemize}
  \item \(\T:=\R/(2\pi\Z)\) is oriented by increasing coordinate. We write
  \(\BZ:=\T_{k_x}\times\T_{k_y}\), \(\M:=\T_{k_x}\times\Gamma_E\) (with
  \(\Gamma_E\) circular and counterclockwise), and
  \(\T^3_\lambda:=\T_{k_x}\times\{|\lambda|=1\}\times\Gamma_E\), each carrying
  the product orientation in the displayed factor order. Under the
  substitution \(\lambda=e^{-ik_y}\), the circle orientation reverses, so
  \(\T^3_\lambda\) has orientation opposite to \(\BZ\times\Gamma_E\).
  \item \(\mathcal{V}^*\) denotes the complex-linear dual of a vector bundle
  \(\mathcal{V}\). Inner products \(\langle\cdot,\cdot\rangle\) are
  conjugate-linear in the first slot. We write \(\GL_m(\C)\) for invertible
  \(m\times m\) matrices, \(\tr\) for the matrix trace, and \(\rank\) for the
  matrix or bundle rank.
  \item Hats distinguish lattice operators (such as \(\widehat{H}(k_x)\) and
  \(\widehat{H}_+(k_x)\)) from finite matrices.
  Finite-dimensional column vectors are boldface
  (\(\boldsymbol{\psi}_n\in\C^N\)), whereas lattice sequences are plain
  (\(\Psi=(\boldsymbol{\psi}_n)_{n\ge 1}\in\mathscr{H}_+\)).
  \item For a smooth complex vector bundle \(\mathcal{V}\) of finite rank over
  a smooth manifold, we write \(\mathcal{V}(p):=\mathcal{V}|_p\) for its fiber
  at \(p\).
  \item For a continuous nonvanishing complex function \(f\) on an oriented
  simple closed curve \(\gamma\), we write
  \(\wind_\gamma f:=\deg(f/|f|:\gamma\to S^1)\).
  If \(f\) and \(\gamma\) are piecewise \(C^1\), then
  \[
    \wind_\gamma f=\frac{1}{2\pi i}\oint_\gamma\frac{df}{f}\in\Z.
  \]
  We orient the unit circle counterclockwise.
\end{itemize}

\begin{table}[htbp]
\centering
\small
\caption{Orientations and crossing signs.}
\label{tab:conventions}
\begin{tabular}{@{}lll@{}}
\toprule
Object & Definition / convention & Sign implication \\
\midrule
Bloch Fourier factor & \(\lambda = e^{-ik_y}\) in \(H(k_x,k_y)\) & Orientation-reversing in \(k_y\) \\
Brillouin zone \(\BZ\) & \(\T_{k_x}\times\T_{k_y}\) with \(dk_x\wedge dk_y\) & Defines \(C_{\mathrm{bulk}}=c_1(\Ran P)\) \\
Parameter torus \(\M\) & \(\T_{k_x}\times\Gamma_E\), \(\Gamma_E\) counterclockwise & \(c_1(\mathcal{V}_<)=C_{\mathrm{bulk}}\) \\
Three-torus \(\T^3_\lambda\) & \(\T_{k_x}\times\{|\lambda|=1\}\times\Gamma_E\) & Opposite to \(\BZ\times\Gamma_E\) \\
Half-space lattice & \(\mathscr{H}_+=\ell^2(\Z_+;\C^N)\), \(n\ge 1\) & Decaying modes have \(|\lambda|<1\) \\
Spectral flow & Finite crossing set, upward positive &
  \multicolumn{1}{r@{}}{\(\SF=\sum_{k_0}\SF_{\mathrm{loc}}(k_0)=+c_1(\mathcal V_<)\)} \\
Index sum & Finite zero set \(Z(s)\) &
  \multicolumn{1}{r@{}}{\(-\SF=\sum_{p_0}\ind_{p_0}(s)=-c_1(\mathcal V_<)\)} \\
Local section index & Isolated crossing \(p_0=(k_0,E_F)\) & \(\ind_{p_0}(s)=-\SF_{\mathrm{loc}}\) \\
Crossing velocity & Simple crossing & \(\SF_{\mathrm{loc}}=\sgn v_F\) \\
\bottomrule
\end{tabular}
\end{table}

Let \(X\) be a smooth closed oriented real surface (in our applications,
\(X=\BZ\) or \(X=\M\)). A continuous matrix-valued function
\(P:X\to\C^{m\times m}\) is called an \emph{idempotent} if
\(P(x)^2=P(x)\) for every \(x\in X\), without requiring \(P(x)\) to be Hermitian.
For a \(C^1\) idempotent \(P\), \(\mathcal{V}=\Ran P\) is a \(C^1\)
subbundle of \(X\times\C^m\) \cite[Chapter~I, Section~4.6; Chapter~II,
Section~4.2]{Kato1995}, with first Chern number
\begin{equation}
  c_1(\mathcal{V})
  := \frac{i}{2\pi}\int_X\tr(P\,dP\wedge dP)\in\Z.
  \label{eq:chern-def}
\end{equation}
Equation~\eqref{eq:chern-def} is, in fact, the Chern--Weil formula
\cite{MilnorStasheff1974,MadsenTornehave1997}. The formula extends
to \(C^1\) idempotents by approximation in \(C^1\) by smooth idempotents.
Throughout this paper, we use the same notation \(c_1(\mathcal{V})\)
for the first Chern class of \(\mathcal{V}\) and its first Chern number,
which is the evaluation of this class on the fundamental class \([X]\)
of the base surface \(X\). For continuous idempotents one
can compute this number using any sufficiently close uniform approximation
by smooth idempotents \cite[Example~3.1.2(c) and Propositions~4.3.2 and~4.5.1]{Blackadar1998}.
In either case, applying the Riesz projection around
\(1\) to a sufficiently close smooth matrix approximation restores
idempotency. We recall the standard identities
\cite{Husemoller1994,MilnorStasheff1974}: for complex vector bundles
\(\mathcal{V},\mathcal{W}\to X\) of finite rank \(r_1,r_2\),
\begin{equation}
  \begin{aligned}
    c_1(\mathcal{V}\oplus\mathcal{W}) &= c_1(\mathcal{V})+c_1(\mathcal{W}), &
    c_1(\det\mathcal{V}) &= c_1(\mathcal{V}),\\
    c_1(\mathcal{V}^*) &= -c_1(\mathcal{V}), &
    c_1(X\times\C^{r_1}) &= 0, &
    c_1(\mathcal{F}^*\mathcal{V}) &= (\deg\mathcal{F})\,c_1(\mathcal{V}),
  \end{aligned}
  \label{eq:chern-props}
\end{equation}
where \(\det\mathcal{V}=\bigwedge^{r_1}\mathcal{V}\) and \(\mathcal{F}:X'\to X\) is a
smooth map between closed oriented surfaces with \(X\) connected.
Here \(\mathcal{F}^*\mathcal{V}\) denotes the \emph{pullback bundle} over \(X'\),
whose fiber at \(p\in X'\) is \(\mathcal{V}(\mathcal{F}(p))\)
(so \(\mathcal{F}^*(\Ran P)=\Ran(P\circ\mathcal{F})\) for an idempotent \(P\)).
The \emph{mapping degree} \(\deg\mathcal{F}\) is the integer \(d\) for which
the pushforward of the fundamental class \([X']\) under \(\mathcal{F}\) equals
\(d\) times \([X]\). Moreover, \(c_1\) is invariant under bundle isomorphisms and
continuous homotopies.

For a smooth section \(s\) of a complex line bundle
\(\mathcal{L}\to X\) with zero set \(Z(s):=\{p\in X:s(p)=0\}\) and an isolated
zero \(p_0\in Z(s)\), choose a local nonvanishing frame \(\tau\) near
\(p_0\), write \(s=\phi\tau\) with a smooth complex-valued function \(\phi\),
and define the local index on a small positively oriented coordinate disk
\(\mathbb{D}_{p_0}\) centering at \(p_0\):
\[
  \ind_{p_0}(s) := \frac{1}{2\pi i}\oint_{\partial\mathbb{D}_{p_0}}\frac{d\phi}{\phi}.
\]
In positively oriented real coordinates \((x^1,x^2)\), an isolated and regular zero has
\begin{equation}
  \ind_{p_0}(s)
  = \sgn\det\begin{pmatrix}
      \partial_1\operatorname{Re}\phi & \partial_2\operatorname{Re}\phi\\
      \partial_1\operatorname{Im}\phi & \partial_2\operatorname{Im}\phi
    \end{pmatrix}_{p_0}.
  \label{eq:regular-index}
\end{equation}
When \(Z(s)\) is finite, the Poincar\'e--Hopf theorem
\cite[Theorem~11.17]{BottTu1982} applies to \(\mathcal{L}\) viewed as an
oriented real rank-\(2\) bundle. Since its Euler class is
\(c_1(\mathcal{L})\) \cite[\S20]{BottTu1982} (see also
\cite{MilnorStasheff1974}), we have
\begin{equation}
  \sum_{p_0\in Z(s)}\ind_{p_0}(s) = c_1(\mathcal{L}).
  \label{eq:poincare-hopf}
\end{equation}

We also use the Schur complement identity \cite[Section~1.1]{HornZhang2005}: for
any block matrix \(\left(\begin{smallmatrix}A&B\\C&D\end{smallmatrix}\right)\)
with \(D\) invertible,
\begin{equation}
  \begin{gathered}
    \begin{pmatrix}A&B\\C&D\end{pmatrix}
    = \begin{pmatrix}I & BD^{-1}\\ 0 & I\end{pmatrix}
      \begin{pmatrix}A-BD^{-1}C & 0\\ 0 & D\end{pmatrix}
      \begin{pmatrix}I & 0\\ D^{-1}C & I\end{pmatrix},\\
    \det\begin{pmatrix}A&B\\C&D\end{pmatrix} = \det D\,\det(A-BD^{-1}C).
  \end{gathered}
  \label{eq:schur}
\end{equation}

\subsection{Essential spectrum and energy contour}

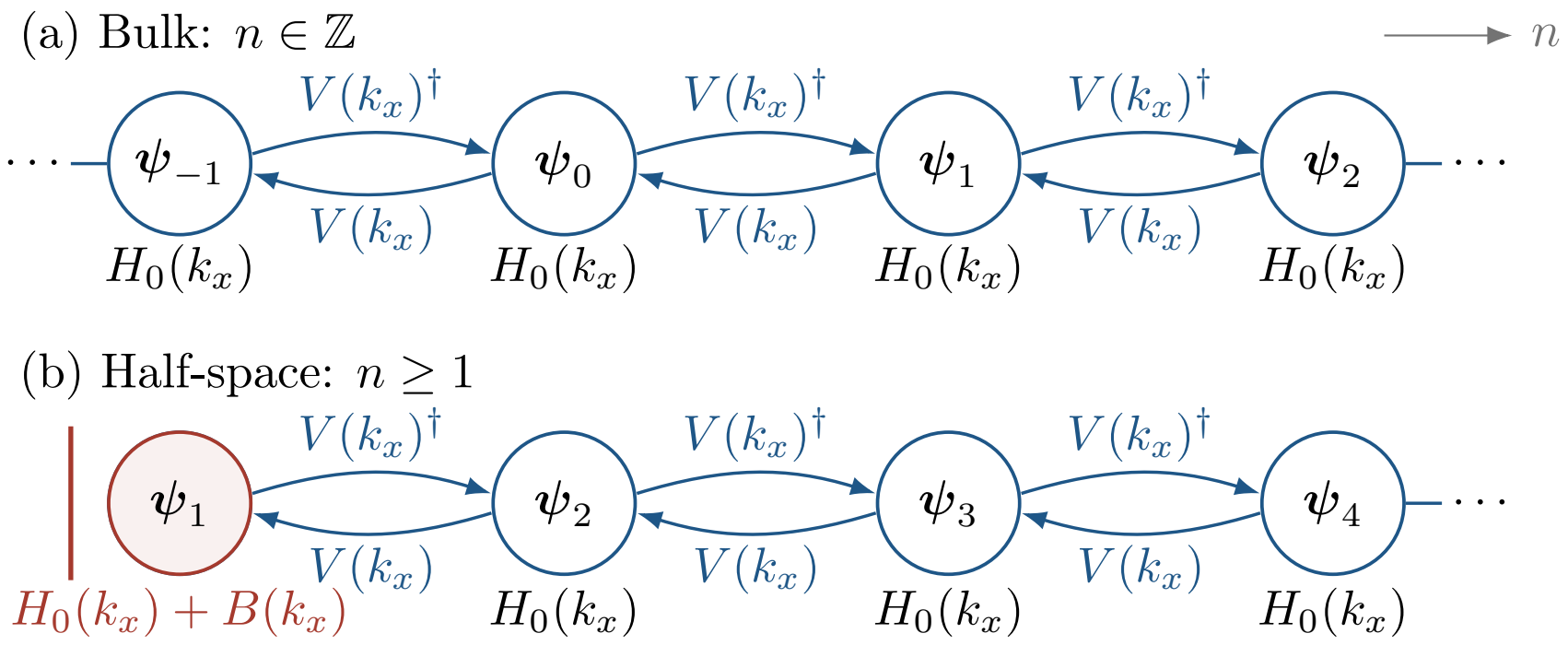
\begin{figure}[htbp]
\centering
\begin{tikzpicture}[x=0.92cm,y=0.92cm,font=\small,
  layer/.style={circle,draw=stableblue,fill=white,line width=.7pt,
    minimum size=10.2mm,inner sep=1pt},
  hopping/.style={-{Latex[length=1.8mm]},line width=.65pt,stableblue}]
  \node[anchor=west] at (-1.4,1.0) {(a) Bulk: \(n\in\Z\)};
  \foreach \j/\n in {0/-1,1/0,2/1,3/2}{
    \node[layer] (p\j) at (3*\j,0) {\(\boldsymbol{\psi}_{\n}\)};
    \node at (3*\j,-.82) {\(H_0(k_x)\)};
  }
  \node at (-1.15,0) {\(\cdots\)};
  \node at (10.15,0) {\(\cdots\)};
  \draw[stableblue,line width=.65pt] (-.85,0)--(p0.west);
  \draw[stableblue,line width=.65pt] (p3.east)--(9.85,0);
  \foreach \j/\l in {0/1,1/2,2/3}{
    \draw[hopping] ([yshift=2pt]p\j.east)
      to[bend left=17] node[above,inner sep=2pt] {\(V(k_x)^\dagger\)}
      ([yshift=2pt]p\l.west);
    \draw[hopping] ([yshift=-2pt]p\l.west)
      to[bend left=17] node[below,inner sep=2pt] {\(V(k_x)\)}
      ([yshift=-2pt]p\j.east);
  }
  \draw[-{Latex[length=1.8mm]},muted] (9.4,1.0)--(10.4,1.0)
    node[right] {\(n\)};

  \node[anchor=west] at (-1.4,-1.65) {(b) Half-space: \(n\ge 1\)};
  \foreach \j/\n in {0/1,1/2,2/3,3/4}{
    \node[layer] (e\j) at (3*\j,-2.65) {\(\boldsymbol{\psi}_{\n}\)};
  }
  \node[layer,draw=boundaryred,fill=boundaryred!7] at (e0)
    {\(\boldsymbol{\psi}_1\)};
  \node[text=boundaryred] at (0,-3.5) {\(H_0(k_x)+B(k_x)\)};
  \foreach \j in {1,2,3}{\node at (3*\j,-3.5) {\(H_0(k_x)\)};}
  \draw[boundaryred,line width=1pt] (-.85,-3.25)--(-.85,-2.05);
  \foreach \j/\l in {0/1,1/2,2/3}{
    \draw[hopping] ([yshift=2pt]e\j.east)
      to[bend left=17] node[above,inner sep=2pt] {\(V(k_x)^\dagger\)}
      ([yshift=2pt]e\l.west);
    \draw[hopping] ([yshift=-2pt]e\l.west)
      to[bend left=17] node[below,inner sep=2pt] {\(V(k_x)\)}
      ([yshift=-2pt]e\j.east);
  }
  \draw[stableblue,line width=.65pt] (e3.east)--(9.85,-2.65);
  \node at (10.15,-2.65) {\(\cdots\)};
\end{tikzpicture}
\caption{Layer structure after partial Fourier transformation in \(x\). In the
nearest-neighbor half-space chain, the boundary layer \(n=1\) carries the
Hermitian onsite term \(B(k_x)\).}
\label{fig:lattice}
\end{figure}

Recall \(\widehat{H}(k_x)\), \(\widehat{H}_+(k_x)\), and \(H(k_x,k_y)\) from
\eqref{eq:intro-bulk}--\eqref{eq:intro-bloch}, and let
\(\mathcal{I}_1:\C^N\to\mathscr{H}_+\) be first-layer insertion
\(\mathcal{I}_1\boldsymbol{w}=(\boldsymbol{w},0,0,\dots)\). Figure~\ref{fig:lattice}
illustrates the bulk and half-space chains. More generally, let \(H\in C(\BZ;\Herm(N))\) be a continuous \(2\pi\)-periodic
Hermitian matrix-valued function on \(\BZ\), called a \emph{continuous bulk
symbol}, with Fourier coefficients
\(V_\ell(k_x):=\frac{1}{2\pi}\int_\T H(k_x,k_y)e^{i\ell k_y}\,dk_y\)
(\(\ell\in\Z\), so \(V_{-\ell}=V_\ell^\dagger\), and \(V_0=H_0\) in
\eqref{eq:intro-bloch}). These define a bounded self-adjoint translation-invariant
operator \(\widehat{H}(k_x)\) on \(\ell^2(\Z;\C^N)\) by
\((\widehat{H}(k_x)\Psi)_n:=\sum_{m\in\Z}V_{m-n}(k_x)\boldsymbol{\psi}_m\).
Restricting \(\widehat{H}(k_x)\) to \(\mathscr{H}_+=\ell^2(\Z_+;\C^N)\) yields
its \emph{half-space truncation with hard-wall boundary condition}, denoted by
\(\widehat{H}_+^{\mathrm{D}}(k_x)\) (or \(\widehat{H}_+^{\mathrm{D}}[H](k_x)\)
when emphasizing the symbol \(H\)):
\[
  \bigl(\widehat{H}_+^{\mathrm{D}}(k_x)\Psi\bigr)_n
  := \sum_{m\ge 1} V_{m-n}(k_x)\boldsymbol{\psi}_m,
  \qquad n\ge 1.
\]
Equivalently, \(\widehat{H}_+^{\mathrm{D}}(k_x)\) is the bounded self-adjoint
block Toeplitz operator with symbol \(k_y\mapsto H(k_x,k_y)\); for the
nearest-neighbor symbol \eqref{eq:intro-bloch}, it coincides with
\eqref{eq:intro-halfspace} for \(B=0\).

\begin{proposition}[Bulk and essential spectrum]
\label{prop:ess-spec}
Let \(\widehat{H}_+(k_x)=\widehat{H}_+^{\mathrm{D}}(k_x)+\widehat{B}(k_x)\) on
\(\mathscr{H}_+\), where \(\widehat{H}_+^{\mathrm{D}}(k_x)\) is the block
Toeplitz operator with continuous Hermitian matrix symbol
\(k_y\mapsto H(k_x,k_y)\in\Herm(N)\) and \(\widehat{B}(k_x)\) is a
norm-continuous periodic family of compact self-adjoint operators. Then for every \(k_x\in\T\) (with no invertibility
assumption on the Fourier coefficients),
\[
  \spec_{\mathrm{ess}}\widehat{H}_+(k_x)
  = \spec\widehat{H}(k_x)
  = \bigcup_{k_y\in\T}\spec H(k_x,k_y).
\]
\end{proposition}
\begin{proof}
Fourier transformation in \(y\) identifies \(\widehat{H}(k_x)\) with
multiplication by \(H(k_x,k_y)\), giving
\(\spec\widehat{H}(k_x)=\bigcup_{k_y\in\T}\spec H(k_x,k_y)\). By standard
block Toeplitz theory for continuous matrix symbols
\cite{BottcherSilbermann2006},
\(\widehat{H}_+^{\mathrm{D}}(k_x)-E\) is Fredholm if and only if
\(\det(H(k_x,k_y)-E I_N)\neq 0\) for all \(k_y\in\T\), so
\(\spec_{\mathrm{ess}}\widehat{H}_+^{\mathrm{D}}(k_x)=\spec\widehat{H}(k_x)\).
Adding the compact self-adjoint perturbation \(\widehat{B}(k_x)\) leaves the
essential spectrum unchanged \cite[Chapter~IV, Theorem~5.35]{Kato1995}.
\end{proof}

Write \(\Sigma_{\mathrm{bulk}}(k_x):=\bigcup_{k_y\in\T}\spec H(k_x,k_y)\) and
\(\Sigma_{\mathrm{bulk}}:=\bigcup_{k_x\in\T}\Sigma_{\mathrm{bulk}}(k_x)\), and
fix a Fermi level \(E_F\in I\subset\R\setminus\Sigma_{\mathrm{bulk}}\) in a
common bulk gap. By Proposition~\ref{prop:ess-spec}, \(\widehat{H}_+(k_x)-E\) is
Fredholm for all \(E\in I\) and \(k_x\in\T\), and any spectrum inside \(I\)
consists of isolated eigenvalues of finite multiplicity. Choose \(E_-\in\R\)
with a strict margin below both \(E_F\) and every half-space spectrum:
\begin{equation}
  E_- < \min\Bigl(E_F,\ \inf_{k_x\in\T}\inf\spec\widehat{H}_+(k_x)\Bigr).
  \label{eq:E-minus}
\end{equation}
Since \(\inf_{k_x}\inf\spec\widehat{H}_+(k_x)\le\inf\Sigma_{\mathrm{bulk}}\)
by Proposition~\ref{prop:ess-spec}, \(E_-\) automatically lies strictly below
\(\Sigma_{\mathrm{bulk}}\) as well. Let \(\Gamma_E\) be the counterclockwise
circle in \(\C\) with diameter \([E_-,E_F]\):
\begin{equation}
  \Gamma_E := \{c + Rz : |z|=1\},
  \qquad
  c := \frac{E_-+E_F}{2},
  \qquad
  R := \frac{E_F-E_-}{2} > 0.
  \label{eq:circle-contour}
\end{equation}
Then \(\Gamma_E\subset\C\setminus\Sigma_{\mathrm{bulk}}\) encloses all bulk
eigenvalues below \(E_F\) and no others, meets \(\R\) transversely at
\(\{E_-,E_F\}\), and crosses \(\R\) upward at \(E_F\)
(Figure~\ref{fig:intro-contour-roadmap}(a)). Put \(\M:=\T_{k_x}\times\Gamma_E\).

\begin{definition}[Occupied Bloch bundle and bulk Chern number]
\label{def:occupied-bloch}
For \((k_x,k_y)\in\BZ\) and a continuous (or \(C^1\)) matrix symbol
\(H(k_x,k_y)\) gapped at \(E_F\), the spectral projection for occupied bands is
\[
  P(k_x,k_y)
  := \mathbf{1}_{(-\infty,E_F)}\bigl(H(k_x,k_y)\bigr)
  = \frac{1}{2\pi i}\oint_{\Gamma_E}
    \bigl(E I_N - H(k_x,k_y)\bigr)^{-1}\,dE,
\]
and the bulk Chern number is \(C_{\mathrm{bulk}}:=c_1(\Ran P)\), given by
\eqref{eq:chern-def} whenever \(H\) is \(C^1\) (and defined topologically by
uniform approximation by \(C^1\) symbols when \(H\) is merely continuous).
\end{definition}

Although the preceding discussion applies to continuous bulk symbols and
compact boundary perturbations, our proof of bulk--edge correspondence
in Sections~\ref{sec:pencil-chern}--\ref{sec:boundary-proof} uses the nearest-neighbor forms of
\(\widehat{H}\), \(\widehat{H}_+\), and \(H\) given in
\eqref{eq:intro-bulk}--\eqref{eq:intro-bloch}, respectively.

\subsection{Spectral flow}
\label{sec:spectral-flow}

Consider a small energy window containing \(E_F\). If no eigenvalue
can escape through the upper endpoint, the increase in the number of
eigenvalues between \(E_F\) and that endpoint counts the net upward
crossings. This endpoint count also works for
multiple crossings and flat bands.

Let \(k_x\mapsto\widehat{A}(k_x)\) be a norm-continuous
periodic loop of bounded self-adjoint operators on a Hilbert space
\(\mathscr{H}\) such that \(E_F\) lies in a common essential spectral gap
\(I\). Following Phillips \cite{Phillips1996} (see also
\cite{DollSchulzBaldesWaterstraat2023}), partition \([0,2\pi]\) into
\(0=\theta_0<\theta_1<\cdots<\theta_J=2\pi\) so that on each subinterval
\([\theta_{j-1},\theta_j]\) there exist fixed endpoints \(a_j<E_F<b_j\) in
\(I\) remaining outside \(\spec\widehat{A}(k_x)\) and enclosing only finitely
many eigenvalues. The spectral flow across \(E_F\) (upward crossings positive)
is
\begin{equation}
  \SF\bigl(\widehat{A}(\cdot)-E_F\bigr)
  := \sum_{j=1}^{J}
     \Bigl(\rank\mathbf{1}_{[E_F,b_j)}\bigl(\widehat{A}(\theta_j)\bigr)
         - \rank\mathbf{1}_{[E_F,b_j)}\bigl(\widehat{A}(\theta_{j-1})\bigr)\Bigr)
  \in \Z.
  \label{eq:sf-def}
\end{equation}
As proved in \cite[Propositions~2 and~3]{Phillips1996}, \eqref{eq:sf-def} is independent
of the partition and interval choices, and is invariant under homotopies of paths
with fixed endpoints preserving the essential gap at \(E_F\).
If \(\widehat{A}_u(k_x)\), \(0\le u\le1\), is a norm-continuous family
of such loops with a common essential gap at \(E_F\), then
\(\SF(\widehat{A}_0(\cdot)-E_F)=\SF(\widehat{A}_1(\cdot)-E_F)\)
\cite[Corollary~3.6]{StarostkaWaterstraat2022}.

A \emph{crossing} occurs at \(k_0\) whenever
\(E_F\in\spec\widehat{A}(k_0)\), even at a tangency. It is
\emph{isolated} if no other crossing occurs near \(k_0\).
The crossing set is closed by norm continuity. If every crossing is
isolated, this set is finite by compactness of \(\T\).
For an isolated crossing \(k_0\), choose \(\eta>0\) so that
\([k_0-\eta,k_0+\eta]\) contains no other crossing. Shrinking \(\eta\)
if necessary, choose \(a<E_F<b\) in \(I\) outside
\(\spec\widehat{A}(k_x)\) throughout this interval.
The \emph{local spectral flow} at \(k_0\) is
\begin{equation}
  \SF_{\mathrm{loc}}\bigl(\widehat{A}(\cdot)-E_F;\,k_0\bigr)
  := \rank\mathbf{1}_{[E_F,b)}\bigl(\widehat{A}(k_0+\eta)\bigr)
     - \rank\mathbf{1}_{[E_F,b)}\bigl(\widehat{A}(k_0-\eta)\bigr)
  \in \Z,
  \label{eq:local-sf}
\end{equation}
which is independent of the isolating window and of sufficiently small \(\eta\). When the crossing set
is finite, \(\SF(\widehat{A}(\cdot)-E_F)=\sum_{k_0}\SF_{\mathrm{loc}}(\widehat{A}(\cdot)-E_F;k_0)\).

Suppose now that \(\widehat{A}(k_x)\) is smooth in operator norm and
that \(E_F\) is a simple eigenvalue at a crossing \(k_F\).
Let \(E_{\mathrm{edge}}(k_x)\) be the corresponding local eigenvalue
branch and choose a smooth normalized eigenvector \(\Psi(k_x)\) in the
range of its rank-one Riesz projection
\cite[Chapter~IV, Section~3.5]{Kato1995}. Differentiating
\(E_{\mathrm{edge}}(k_x)=\langle\Psi(k_x),\widehat{A}(k_x)\Psi(k_x)\rangle\)
yields
\[
  E_{\mathrm{edge}}'
  = \langle\Psi',\widehat{A}\Psi\rangle
    + \bigl\langle\Psi,(\partial_{k_x}\widehat{A})\Psi\bigr\rangle
    + \langle\Psi,\widehat{A}\Psi'\rangle.
\]
Since \(\widehat{A}\Psi=E_{\mathrm{edge}}\Psi\) and \(\widehat{A}\) is
self-adjoint, the first and third terms combine to
\(E_{\mathrm{edge}}\frac{d}{dk_x}\|\Psi\|^2=0\), giving
\begin{equation}
  v_F := E_{\mathrm{edge}}'(k_F)
  = \bigl\langle\Psi(k_F),\bigl(\partial_{k_x}\widehat{A}(k_F)\bigr)\Psi(k_F)\bigr\rangle.
  \label{eq:hf}
\end{equation}
A crossing \(k_F\) is \emph{simple} if \(E_F\) is a simple eigenvalue of
\(\widehat{A}(k_F)\) and the corresponding branch has nonzero velocity
\(v_F\). Every simple crossing is isolated and satisfies
\(\SF_{\mathrm{loc}}(\widehat{A}(\cdot)-E_F;k_F)=\sgn v_F\).
If every crossing is simple (the \emph{simple-crossing condition}), then
\begin{equation}
  \SF\bigl(\widehat{A}(\cdot)-E_F\bigr) = \sum_{k_F}\sgn v_F.
  \label{eq:sf-crossings}
\end{equation}

\section{Linear Matrix Pencils and the Stable Bundle}
\label{sec:pencil-chern}

Our goal is to identify \(c_1(\mathcal V_<)\) with \(C_{\mathrm{bulk}}\).
Although the two bundles live on different tori, each is obtained from a
contour integral of a linear matrix pencil: in the first case the contour
encloses the occupied bands, and in the second it selects modes decaying
into the bulk.
\begin{center}
\small
\begin{tabular}{@{}llll@{}}
\toprule
Base & Circle variable & Pencil & Selected bundle\\
\midrule
\(\BZ\) & \(z\), \(E=c+Rz\) & \(E I_N-H(k_x,k_y)\) & \(\Ran P\)\\
\(\M\) & \(\lambda=e^{-ik_y}\) & \(\lambda\mathbb V(k_x)-\mathbb A(k_x,E)\) & \(\mathcal V_< =\Ran \Pi_<\)\\
\bottomrule
\end{tabular}
\end{center}
Up to orientation, both rows parametrize the same three-torus
\(\T^3_\lambda=\T_{k_x}\times\{|\lambda|=1\}\times\Gamma_E\) (via
\(\lambda=e^{-ik_y}\) and \(E=c+Rz\)). The key step is to express both Chern
numbers as the integral of the three-form \(\omega_3(G)\) (defined in
\eqref{eq:omega3} below) of the bulk Green
function \(G=(EI_N-H)^{-1}\): for the energy pencil \(E I_N-H(k_x,k_y)\),
Proposition~\ref{prop:linear-pencil}\textup{(iii)} yields this integral
directly, whereas for the companion pencil
\(\lambda\mathbb V(k_x)-\mathbb A(k_x,E)\), a Schur factorization reduces
its integral to that of \(G\).

\subsection{The three-form and its product rule}

For a smooth map \(F:Y\to\GL_m(\C)\) on any smooth manifold \(Y\), define the
three-form \cite{IshikawaMatsuyama1986,IshikawaMatsuyama1987,Volovik1988,Gurarie2011}
\begin{equation}
  \omega_3(F) := \frac{1}{6}\tr\bigl((F\,dF^{-1})^{\wedge 3}\bigr).
  \label{eq:omega3}
\end{equation}
On a closed oriented three-manifold \(Y\), the normalized integral
\((2\pi i)^{-2}\int_Y\omega_3(F)\) is the three-dimensional analogue of
the winding number \((2\pi i)^{-1}\oint\tr(F^{-1}dF)\) on a circle.
Both are additive under multiplication and invariant under homotopies
through invertible matrices.

\begin{remark*}[Closedness of \(\omega_3(F)\)]
Setting \(a:=F^{-1}dF\), we have \(F\,dF^{-1}=-F a F^{-1}\) and
\(da=-a\wedge a\). Hence \(\omega_3(F)=-\frac16\tr(a^{\wedge3})\)
and \(d\omega_3(F)=\frac16\tr(a^{\wedge4})=0\) in every dimension.
Indeed, for matrix-valued differential forms \(\alpha\) of degree \(p\) and
\(\beta\) of degree \(q\), anticommutativity of the scalar wedge product
\cite{BottTu1982,MadsenTornehave1997} yields the graded cyclicity identity
\(\tr(\alpha\wedge\beta)=\sum_{j,k}\alpha_{jk}\wedge\beta_{kj}
  =(-1)^{pq}\sum_{j,k}\beta_{kj}\wedge\alpha_{jk}=(-1)^{pq}\tr(\beta\wedge\alpha)\).
Applying this to the one-form \(a\) and the three-form \(a^{\wedge 3}\) gives
\(\tr(a^{\wedge 4})=(-1)^3\tr(a^{\wedge 4})\), hence \(\tr(a^{\wedge 4})=0\).
\end{remark*}

\Needspace{10\baselineskip}
\begin{lemma}[Polyakov--Wiegmann formula \cite{PolyakovWiegmann1984}]
\label{lem:PW}
For smooth maps \(F,G:Y\to\GL_m(\C)\),
\[
  \omega_3(FG)
  = \omega_3(F) + \omega_3(G)
    + \frac{1}{2}\,d\tr\bigl(F^{-1}dF\wedge dG\,G^{-1}\bigr).
\]
On a closed smooth oriented three-manifold \(Y\) we obtain the following identities.
\begin{enumerate}[\rm(i)]
  \item \(\int_Y\omega_3(FG)=\int_Y\omega_3(F)+\int_Y\omega_3(G)\) and
  \(\int_Y\omega_3(F^{-1})=-\int_Y\omega_3(F)\).
  \item \(\omega_3(F\oplus G)=\omega_3(F)+\omega_3(G)\) for direct
  sums of possibly different sizes.
  \item \(\omega_3(F)=0\) whenever \(F\) depends on at most two real coordinates on each chart.
  \item \(\int_Y\omega_3(F_u)\) is constant along any smooth homotopy
  \(u\in[0,1]\mapsto F_u:Y\to\GL_m(\C)\).
\end{enumerate}
\end{lemma}
\begin{proof}
Put \(\alpha_0=F^{-1}dF\) and \(\beta_0=dG\,G^{-1}\). Since
\((FG)^{-1}d(FG)=G^{-1}(\alpha_0+\beta_0)G\), we expand the cube
under the trace. Cyclic permutations of three one-forms have positive
sign, so the mixed terms fall into two groups of three,
\[
\tr((\alpha_0+\beta_0)^{\wedge3})
=\tr(\alpha_0^{\wedge3})+\tr(\beta_0^{\wedge3}) +3\tr(\alpha_0\wedge\alpha_0\wedge\beta_0
+\alpha_0\wedge\beta_0\wedge\beta_0).
\]
Since \(d\alpha_0=-\alpha_0\wedge\alpha_0\) and
\(d\beta_0=\beta_0\wedge\beta_0\), the mixed terms in
\(-\omega_3(FG)\) sum to
\(-\frac{1}{2}d\tr(\alpha_0\wedge\beta_0)\), proving the product identity. Stokes'
theorem yields (i), properties (ii)--(iii) follow from \eqref{eq:omega3}, and
(iv) follows from closedness of \(\omega_3\) on \([0,1]\times Y\) by Stokes'
theorem.
\end{proof}

\subsection{A pencil on the unit circle}

For a smooth family of linear matrix pencils \(S(x,z)=zW(x)-A(x)\) invertible
on the unit circle \(|z|=1\), the leading coefficient \(W(x)\) may be singular
and its rank may vary with \(x\). Consequently, one cannot reduce the
difference equation \(W(x)\boldsymbol{\xi}_{n+1}=A(x)\boldsymbol{\xi}_n\) to
an ordinary transfer matrix \(W(x)^{-1}A(x)\), nor isolate its decaying modes
via a standard resolvent. Rather than inverting \(W(x)\) or passing to a
canonical form \cite[Chapter~XII]{Gantmacher1959},
\cite{GohbergLancasterRodman2009}, we normalize at a single point of the unit
circle where invertibility is guaranteed, writing
\(S(x,z)=S(x,1)[I_m+(z-1)K(x)]\) with \(K(x)=S(x,1)^{-1}W(x)\). Since
\(S(x,1)\) is invertible, for \(z\neq 1\) the generalized eigenvalue equation
\(S(x,z)\boldsymbol{v}=0\) becomes the ordinary eigenvalue equation
\[
  [I_m+(z-1)K(x)]\boldsymbol{v}=0
  \iff
  K(x)\boldsymbol{v}=\kappa\boldsymbol{v},
  \qquad \kappa=(1-z)^{-1}.
\]
Equivalently, \(z=1-\kappa^{-1}\). This M\"obius change of spectral variable
maps the interior of the unit disk \(|z|<1\) onto the open half-plane
\(\operatorname{Re}\kappa>1/2\), and sends the exterior \(|z|>1\) together with
the singular subspace \(\ker W(x)\) (\(z=\infty\)) into the complementary
half-plane \(\operatorname{Re}\kappa<1/2\), with \(\ker W(x)\) placed at
\(\kappa=0\). Unlike the non-convex exterior \(|z|>1\), both half-planes are
convex, allowing a direct linear homotopy from \(K(x)\) to its spectral
projection \(P(x)\).

Proposition~\ref{prop:linear-pencil} below establishes the three properties of
this normalized pencil used in the next subsection: the smooth spectral
splitting of \(K(x)\) across \(\operatorname{Re}\kappa=1/2\), the
reconstruction of all bounded (exponentially decaying) forward solutions from
\(\Ran P(x)\) with smooth and holomorphic parameter dependence, and the
three-form formula identifying \(c_1(\Ran P)\) with the winding integral of
\(\omega_3(S^{-1})\) over \(X\times S^1\), where \(S^1=\{z\in\C:|z|=1\}\) is
the unit circle.

\begin{proposition}[Linear pencil on the unit circle]
\label{prop:linear-pencil}
Let \(X\) be a smooth closed oriented real surface, and let
\(S(x,z):=z W(x)-A(x)\in\C^{m\times m}\) be a smooth family of square matrix
pencils invertible for all \(x\in X\) and \(|z|=1\) (neither \(W\) nor \(A\)
need be invertible). Set
\[
  K(x) := S(x,1)^{-1}W(x),
  \qquad
  P(x) := \frac{1}{2\pi i}\oint_{|z|=1} S(x,z)^{-1}W(x)\,dz,
\]
with counterclockwise orientation. The following statements hold.
\begin{enumerate}[\rm(i)]
  \item \(P(x)\) is the spectral projection of \(K(x)\) onto the generalized
  eigenspaces associated with eigenvalues having real part strictly greater
  than \(1/2\). In particular, \(P(x)\) is
  a smooth idempotent, \(\ker W(x)\subset\ker P(x)\), and
  \(\rank P(x)=\wind_{|z|=1}\det S(x,z)\).
  \item \(\Ran P(x)\) consists precisely of the initial vectors
  \(\boldsymbol{\xi}_1\) of square-summable (equivalently, bounded) forward
  solutions of \(W(x)\boldsymbol{\xi}_{n+1}=A(x)\boldsymbol{\xi}_n\)
  (\(n\ge 1\)). Each such initial vector determines a unique bounded
  forward solution, which decays exponentially. In local frames the
  reconstruction map
  \[
    \Ran P(x)\longrightarrow\ell^2(\Z_+;\C^m),\qquad
    \boldsymbol{\xi}_1\longmapsto(\boldsymbol{\xi}_n)_{n\ge1},
  \]
  depends smoothly on \(x\) and holomorphically on any holomorphic
  parameter of \(W,A\) when the frames are holomorphic in that parameter.
  \item With the product orientation on \(X\times S^1\) (\(S^1=\{z\in\C:|z|=1\}\)),
  \begin{equation}
    c_1(\Ran P)
    = \frac{1}{(2\pi i)^2}\int_{X\times S^1}\omega_3\bigl(S^{-1}\bigr).
  \end{equation}
\end{enumerate}
Parts \textup{(i)} and \textup{(ii)} are local in the parameter and
remain valid on an arbitrary smooth parameter manifold.
\end{proposition}
\begin{proof}
\emph{Step 1. Separate the spectrum.} Since \(S(x,z)=S(x,1)+(z-1)W(x)=S(x,1)[I_m+(z-1)K(x)]\), invertibility on
\(|z|=1\) means that for every eigenvalue \(\kappa\in\spec K(x)\), the linear
function \(1+(z-1)\kappa\) does not vanish on \(|z|=1\). For \(\kappa=0\),
this factor is \(1\). For \(\kappa\neq 0\), its root \(z=1-\kappa^{-1}\)
satisfies
\begin{equation}
  \begin{aligned}
    |1-\kappa^{-1}|<1 &\iff |\kappa-1|^2<|\kappa|^2 \iff \operatorname{Re}\kappa > \frac{1}{2},\\
    |1-\kappa^{-1}|=1 &\iff |\kappa-1|^2=|\kappa|^2 \iff \operatorname{Re}\kappa = \frac{1}{2}.
  \end{aligned}
  \label{eq:kappa-halfplane}
\end{equation}
Hence \(\spec K(x)\) is disjoint from the line \(\operatorname{Re}\kappa=1/2\).
From \(S(x,z)=S(x,1)[I_m+(z-1)K(x)]\) and \(K(x)=S(x,1)^{-1}W(x)\), we obtain
\[
  S(x,z)^{-1}W(x)
  = [I_m+(z-1)K(x)]^{-1}S(x,1)^{-1}W(x)
  = [I_m+(z-1)K(x)]^{-1}K(x).
\]
Holomorphic functional calculus therefore gives \(P(x)=f(K(x))\), where
\(f(0)=0\) and, for \(\kappa\neq 0\), writing
\(\frac{\kappa}{1+(z-1)\kappa}=\frac{1}{z-(1-\kappa^{-1})}\) yields
\[
  f(\kappa)
  := \frac{1}{2\pi i}\oint_{|z|=1}\frac{\kappa}{1+(z-1)\kappa}\,dz
  = \begin{cases}
      1, & \operatorname{Re}\kappa > 1/2,\\
      0, & \operatorname{Re}\kappa < 1/2,
    \end{cases}
\]
by \eqref{eq:kappa-halfplane} and Cauchy's integral formula.
Thus \(P(x)\) is the smooth spectral idempotent for
\(\operatorname{Re}\kappa>1/2\) (including all Jordan blocks). Since
\(\ker W(x)\subset\ker K(x)\), it lies in the \(\kappa=0\) eigenspace inside
\(\ker P(x)\). Finally, writing \(\kappa_1,\dots,\kappa_m\) for the
eigenvalues of \(K(x)\) counted with algebraic multiplicity, the factorization
\(S(x,z)=S(x,1)[I_m+(z-1)K(x)]\) gives
\[
  \det S(x,z) = \det S(x,1)\prod_{j=1}^{m}\bigl(1+(z-1)\kappa_j\bigr).
\]
Since \(\det S(x,1)\) is independent of \(z\), and by \eqref{eq:kappa-halfplane}
each factor \(1+(z-1)\kappa_j\) has winding number \(1\) around \(|z|=1\) when
\(\operatorname{Re}\kappa_j>1/2\) and \(0\) when \(\operatorname{Re}\kappa_j<1/2\),
summing over \(j\) yields \(\wind_{|z|=1}\det S(x,z)=\rank P(x)\).

\emph{Step 2. Reconstruct the decaying solutions.} Since \(S(x,1)=W(x)-A(x)\) is
invertible, multiplying the difference equation
\(W(x)\boldsymbol{\xi}_{n+1}=A(x)\boldsymbol{\xi}_n\) on the left by
\(S(x,1)^{-1}\) yields the equivalent equation
\(S(x,1)^{-1}W(x)\boldsymbol{\xi}_{n+1}=S(x,1)^{-1}A(x)\boldsymbol{\xi}_n\).
Because \(A(x)=W(x)-S(x,1)\), we have
\(S(x,1)^{-1}A(x)=S(x,1)^{-1}W(x)-I_m=K(x)-I_m\), so this equation becomes
\[
  K\boldsymbol{\xi}_{n+1} = (K-I_m)\boldsymbol{\xi}_n,
  \qquad n\ge 1.
\]
Since \(P\) is a spectral projection of \(K\), the subspaces \(\Ran P\) and
\(\ker P\) are both \(K\)-invariant. Splitting
\(\boldsymbol{\xi}_n=\boldsymbol{\xi}_n^++\boldsymbol{\xi}_n^-\)
along \(\C^m=\Ran P\oplus\ker P\) and letting \(K_+,K_-\) be the
restrictions of \(K\) to \(\Ran P\) and \(\ker P\) therefore decouples the
system into \(K_+\boldsymbol{\xi}_{n+1}^+=(K_+-I)\boldsymbol{\xi}_n^+\) and
\(K_-\boldsymbol{\xi}_{n+1}^-=(K_--I)\boldsymbol{\xi}_n^-\). We have
\(0\notin\spec K_+\) (since \(\operatorname{Re}\kappa>1/2\)) and
\(1\notin\spec K_-\) (since \(\operatorname{Re}\kappa<1/2\)), so multiplying
the first equation by \(K_+^{-1}\) and the second by \((K_--I)^{-1}\) gives
\[
  \boldsymbol{\xi}_{n+1}^+ = \bigl(I-K_+^{-1}\bigr)\boldsymbol{\xi}_n^+,
  \qquad
  \boldsymbol{\xi}_n^- = (K_--I)^{-1}K_-\boldsymbol{\xi}_{n+1}^-.
\]
By \eqref{eq:kappa-halfplane}, every eigenvalue \(1-\kappa^{-1}\) of
\(I-K_+^{-1}\) and every eigenvalue \(\kappa(\kappa-1)^{-1}=(1-\kappa^{-1})^{-1}\)
of \((K_--I)^{-1}K_-\) (interpreted as \(0\) at \(\kappa=0\)) has modulus
strictly less than \(1\). Hence if \(\{\boldsymbol{\xi}_n\}\) is bounded,
iterating the second equation \(q\) times yields
\(\|\boldsymbol{\xi}_n^-\|\le C \rho_0^q\|\boldsymbol{\xi}_{n+q}^-\|\to 0\)
for some \(\rho_0<1\), forcing \(\boldsymbol{\xi}_n^-=0\) for all \(n\ge 1\).
Conversely, any \(\boldsymbol{\xi}_1=\boldsymbol{\xi}_1^+\in\Ran P\)
generates a unique exponentially decaying forward solution
\(\boldsymbol{\xi}_n=(I-K_+^{-1})^{n-1}\boldsymbol{\xi}_1\).

\emph{Step 3. Control parameter dependence.}
Near each \(x_0\) choose \(r_0<1\) larger than the spectral radius of
\(I-K_+(x)^{-1}\) throughout a small neighborhood. On \(\Ran P(x)\), since \(K_+\) is invertible, Step~1 gives
\(S(x,z)^{-1}W(x)=[I+(z-1)K_+]^{-1}K_+=[K_+^{-1}+(z-1)I]^{-1}
  =(zI-(I-K_+(x)^{-1}))^{-1}\). On \(\ker P(x)\) it is holomorphic
throughout the closed unit disk. The Cauchy formula therefore gives
\[
  (I-K_+(x)^{-1})^{n-1}P(x)
  = \frac{1}{2\pi i}\oint_{|z|=r_0} z^{n-1}S(x,z)^{-1}W(x)\,dz,
  \qquad n\ge 1.
\]
Differentiating under the integral sign yields uniform \(O(r_0^n)\) bounds for
all derivatives in \(x\), proving \(\ell^2\)-smoothness (and holomorphy in any
holomorphic parameter of \(W,A\)).

\emph{Step 4. Deform \(K\) to \(P\).} Since \(S(x,z)^{-1}=[I_m+(z-1)K(x)]^{-1}S(x,1)^{-1}\) and
\(S(x,1)^{-1}\) depends only on the two-dimensional base \(X\),
Lemma~\ref{lem:PW}(i),(iii) yields
\[
  \int_{X\times S^1}\omega_3(S^{-1})
  = \int_{X\times S^1}\omega_3\bigl((I_m+(z-1)K)^{-1}\bigr).
\]
Because the two open half-planes \(\operatorname{Re}\kappa>1/2\) and
\(\operatorname{Re}\kappa<1/2\) are convex, under the linear homotopy
\(K_u=(1-u)K+uP\) (\(0\le u\le 1\)), eigenvalues on
\(\Ran P\) move along segments to \(1\), and those on \(\ker P\) move
along segments to \(0\) (Figure~\ref{fig:pencil-deformation}).
No eigenvalue crosses \(\operatorname{Re}\kappa=1/2\). Thus
\(I_m+(z-1)K_u\) stays invertible for \(|z|=1\) by
\eqref{eq:kappa-halfplane}, and Lemma~\ref{lem:PW}(iv) allows us to
evaluate the integral at \(u=1\).

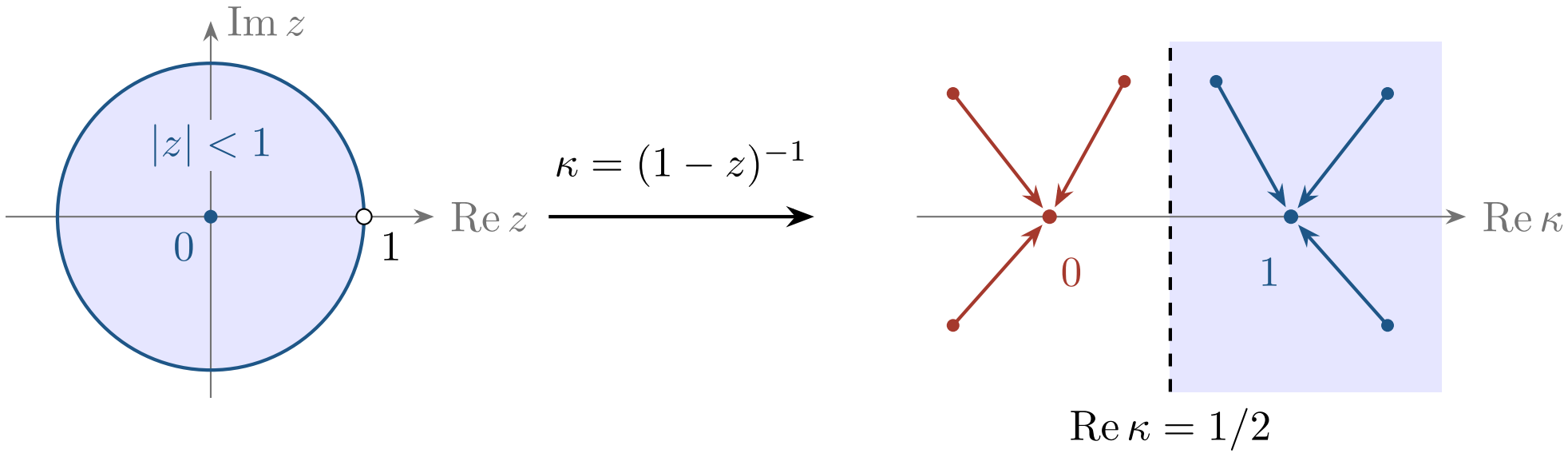
\begin{figure}[H]
\centering
\begin{tikzpicture}[>=Stealth,font=\small]
\begin{scope}[xshift=-3.7cm]
  \fill[paleblue] (0,0) circle (1.27);
  \draw[->,muted] (-1.7,0)--(1.85,0) node[right] {\(\operatorname{Re}z\)};
  \draw[->,muted] (0,-1.5)--(0,1.62) node[right] {\(\operatorname{Im}z\)};
  \draw[thick,stableblue] (0,0) circle (1.27);
  \fill[stableblue] (0,0) circle (1.6pt) node[below left] {\(0\)};
  \node[stableblue,fill=paleblue,inner sep=1pt] at (0,.59) {\(|z|<1\)};
  \draw[fill=white] (1.27,0) circle (1.8pt) node[below right] {\(1\)};
\end{scope}
\draw[->,thick] (-.9,0)--(1.3,0) node[midway,above=3pt] {\(\kappa=(1-z)^{-1}\)};
\begin{scope}[xshift=4.25cm]
  \fill[paleblue] (0,-1.45) rectangle (2.25,1.45);
  \draw[->,muted] (-2.1,0)--(2.45,0) node[right] {\(\operatorname{Re}\kappa\)};
  \draw[dashed,thick] (0,-1.45)--(0,1.45);
  \node[below] at (0,-1.45) {\(\operatorname{Re}\kappa=1/2\)};
  \foreach \i/\c/\lab in {-1/boundaryred/0,1/stableblue/1}{
    \fill[\c] (\i,0) circle (1.7pt);
    \node[\c,below=6pt] at (\i*.82,0) {\(\lab\)};
    \foreach \a/\b in {1.8/1.02,.38/1.12,1.8/-.9}{
      \fill[\c] (\i*\a,\b) circle (1.5pt);
      \draw[-{Stealth[length=1.9mm]},\c,thick,shorten >=2.5pt] (\i*\a,\b)--(\i,0);
    }
  }
\end{scope}
\end{tikzpicture}
\caption{The unit disk maps to the shaded half-plane. The arrows in the
\(\kappa\)-plane show the deformation \(K_u\) of the two spectral groups.
The point \(z=1\) maps to infinity.}
\label{fig:pencil-deformation}
\end{figure}

\emph{Step 5. Integrate over the circle.} We integrate out the circle variable
to recover the curvature form of \(\Ran P\). At \(u=1\) we have
\(F_1(x,z):=(I_m+(z-1)P(x))^{-1}=(I_m-P(x))+z^{-1}P(x)\) and
\(F_1^{-1}=I_m-P(x)+zP(x)\). Differentiating gives
\[
  F_1\,dF_1^{-1}
  = \bigl(I_m-P+z^{-1}P\bigr)\bigl(P\,dz+(z-1)\,dP\bigr)
  = \nu_1 + \nu_2,
\]
where \(\nu_1:=z^{-1}P\,dz\) and \(\nu_2:=(z-1)(I_m-P+z^{-1}P)\,dP\).
Since \(X\) is two-dimensional, only terms containing exactly one factor
of \(dz\) contribute to the cube. Graded cyclicity gives
\(\tr((\nu_1+\nu_2)^{\wedge 3})=3\tr(\nu_1\wedge\nu_2\wedge\nu_2)\).
Differentiating \(P^2=P\) gives \(dP=P\,dP+dP\,P\), whence \(P\,dP\,P=0\) and
\(P\,dP(I_m-P)=P\,dP\), as well as \((I_m-P)\,dP\,P=(I_m-P)\,dP\). Multiplying
out yields
\[
  P(I_m-P+z^{-1}P)\,dP\wedge(I_m-P+z^{-1}P)\,dP
  = z^{-1}P\,dP\wedge(I_m-P)\,dP
  = z^{-1}P\,dP\wedge dP,
\]
and therefore
\[
  \tr\bigl(\nu_1\wedge\nu_2\wedge\nu_2\bigr)
  = \frac{(z-1)^2}{z^2}\,\tr(P\,dP\wedge dP)\wedge dz,
  \qquad
  \omega_3(F_1) = \frac{(z-1)^2}{2z^2}\,\tr(P\,dP\wedge dP)\wedge dz.
\]
Since \(\operatorname{Res}_{z=0}\frac{(z-1)^2}{2z^2}=-1\), integrating over
\(z\in S^1\) and dividing by \((2\pi i)^2\) yields
\[
  \frac{1}{(2\pi i)^2}\int_{X\times S^1}\omega_3(S^{-1})
  = \frac{-2\pi i}{(2\pi i)^2}\int_X\tr(P\,dP\wedge dP)
  = \frac{i}{2\pi}\int_X\tr(P\,dP\wedge dP)
  = c_1(\Ran P).
  \qedhere
\]
\end{proof}

\subsection{Comparing the two Chern numbers}

In the half-space eigenvalue equation \((\widehat{H}_+(k_x)-E)\Psi=0\), the layers
\(n\ge 2\) obey
\begin{equation}
  V(k_x)^\dagger\boldsymbol{\psi}_{n-1}
  + \bigl(H_0(k_x)-E I_N\bigr)\boldsymbol{\psi}_n
  + V(k_x)\boldsymbol{\psi}_{n+1} = 0,
  \qquad n\ge 2.
  \label{eq:bulk-rec}
\end{equation}
Putting
\(\boldsymbol{\Psi}_n:=(\boldsymbol{\psi}_{n+1},\boldsymbol{\psi}_n)^{\mathrm{T}}\in\C^N\oplus\C^N\)
for \(n\ge 1\), \eqref{eq:bulk-rec} is equivalent to the first-order difference
equation
\begin{equation}
  \mathbb{V}(k_x)\boldsymbol{\Psi}_{n+1} = \mathbb{A}(p)\boldsymbol{\Psi}_n,
  \qquad n\ge 1,
  \label{eq:descriptor-rec}
\end{equation}
with \(\mathbb{V},\mathbb{A}\) and the companion pencil
\(\mathbb{S}(p,\lambda)=\lambda\mathbb{V}(k_x)-\mathbb{A}(p)\) defined in
\eqref{eq:intro-pencil}. Set
\(Q(k_x,\lambda,E):=V(k_x)\lambda^2+(H_0(k_x)-E I_N)\lambda+V(k_x)^\dagger\).
For \(\lambda\neq 0\), the Schur identity \eqref{eq:schur} gives
\begin{equation}
  \mathbb{S}(p,\lambda)
  = \begin{pmatrix}I_N & \lambda^{-1}V(k_x)^\dagger\\ 0 & I_N\end{pmatrix}
    \begin{pmatrix}\lambda^{-1}Q(k_x,\lambda,E) & 0\\ 0 & \lambda I_N\end{pmatrix}
    \begin{pmatrix}I_N & 0\\ -\lambda^{-1}I_N & I_N\end{pmatrix},
  \label{eq:pencil-schur}
\end{equation}
and hence \(\det\mathbb{S}(p,\lambda)=\det Q(k_x,\lambda,E)\) for all
\(\lambda\in\C\). On the unit circle \(\lambda=e^{-ik_y}\), we have
\(\lambda^{-1}Q(k_x,\lambda,E)=H(k_x,k_y)-E I_N\), so
\(\mathbb{S}(k_x,E,\lambda)\) is invertible on \(|\lambda|=1\) whenever
\(E\notin\Sigma_{\mathrm{bulk}}(k_x)\). Consequently, the contour projection
\(\Pi_<(k_x,E)\) in \eqref{eq:intro-proj} and its fiber
\(\mathcal{V}_<(k_x,E):=\Ran\Pi_<(k_x,E)\) are well-defined (smooth in \(k_x\)
and holomorphic in \(E\)) throughout \(\mathcal D\) defined before
Theorem~\ref{thm:main}, and in particular on \(\M\).

\Needspace{9\baselineskip}
\begin{remark}[Invertible hopping]
When \(V(k_x)\in\GL_N(\C)\), \(\mathbb{V}(k_x)\) is invertible and the pencil
factors as \(\mathbb{S}(p,\lambda)=\mathbb{V}(k_x)(\lambda I_{2N}-T(p))\),
where
\[
  T(p) := \mathbb{V}(k_x)^{-1}\mathbb{A}(p)
  = \begin{pmatrix}
      V(k_x)^{-1}(E I_N-H_0(k_x)) & -V(k_x)^{-1}V(k_x)^\dagger\\
      I_N & 0
    \end{pmatrix}
\]
is the ordinary transfer matrix. In that case, \(\Pi_<(p)\) is the usual
Riesz projection of \(T(p)\) inside \(|\lambda|=1\), and the auxiliary layer
amplitude \(\boldsymbol{\psi}_0\) is uniquely recovered from
\((\boldsymbol{\psi}_2,\boldsymbol{\psi}_1)\) by
\(V^\dagger\boldsymbol{\psi}_0=(E-H_0)\boldsymbol{\psi}_1-V\boldsymbol{\psi}_2\).
\end{remark}

\begin{proposition}[Stable bundle and equality of Chern numbers]
\label{prop:stable-equals-bulk}
With the coordinate projections \(\mathcal{P}_1(\boldsymbol{u},\boldsymbol{w})^{\mathrm{T}}:=\boldsymbol{u}\) and
\(\mathcal{P}_2(\boldsymbol{u},\boldsymbol{w})^{\mathrm{T}}:=\boldsymbol{w}\) on
\(\C^N\oplus\C^N\) and \(\Pi_<\) from \eqref{eq:intro-proj}, the stable bundle
\(\mathcal{V}_<:=\Ran\Pi_<\subset\M\times(\C^N\oplus\C^N)\) has constant rank
\(N\). More generally, for every \((k_x,E)\in\mathcal D\),
evaluation at the first two layers,
\(\Psi\mapsto(\boldsymbol{\psi}_2,\boldsymbol{\psi}_1)^{\mathrm{T}}\),
defines a linear isomorphism from the space of \(\ell^2\)-solutions of the bulk
difference equation \eqref{eq:bulk-rec} (\(n\ge 2\)) onto
\(\mathcal{V}_<(k_x,E)\). We call its inverse
\(U(k_x,E):\mathcal{V}_<(k_x,E)\to\mathscr{H}_+\) the \emph{reconstruction
map}; it sends each initial pair
\((\boldsymbol{\psi}_2,\boldsymbol{\psi}_1)^{\mathrm{T}}\in\mathcal{V}_<(k_x,E)\)
to the unique exponentially decaying solution
\(\Psi=(\boldsymbol{\psi}_n)_{n\ge 1}\in\mathscr{H}_+\) of
\eqref{eq:bulk-rec}. If the local frame is smooth in \(k_x\) and holomorphic
in \(E\), the reconstruction map has the same regularity. Moreover,
\begin{equation}
  C_{\mathrm{bulk}}
  = -\frac{1}{(2\pi i)^2}\int_{\T^3_\lambda}\omega_3(G)
  = -\frac{1}{(2\pi i)^2}\int_{\T^3_\lambda}\omega_3(\mathbb{S}^{-1})
  = c_1(\mathcal{V}_<),
  \label{eq:chern-equality}
\end{equation}
where \(G(k_x,\lambda,E):=(E I_N-H(k_x,k_y))^{-1}\) with \(\lambda=e^{-ik_y}\).
\end{proposition}
\begin{proof}
We follow the two rows of the table at the start of this section.

\emph{Occupied states.} On \(X=\BZ\) with \(E=c+Rz\) along the circular contour
\eqref{eq:circle-contour}, set \(S_E(k_x,k_y,z):=(c+Rz)I_N-H(k_x,k_y)=G^{-1}\),
whose leading coefficient is \(W=R I_N\). The contour integral
\(\frac{1}{2\pi i}\oint_{|z|=1}S_E^{-1}R\,dz=\frac{1}{2\pi i}\oint_{\Gamma_E}(E I_N-H)^{-1}\,dE\)
is precisely the occupied projector \(P(k_x,k_y)\) of
Definition~\ref{def:occupied-bloch}. Proposition~\ref{prop:linear-pencil}(iii) gives
\[
  C_{\mathrm{bulk}} = c_1(\Ran P)
  = \frac{1}{(2\pi i)^2}\int_{\BZ\times\Gamma_E}\omega_3(G)
  = -\frac{1}{(2\pi i)^2}\int_{\T^3_\lambda}\omega_3(G),
\]
where the sign comes from the orientation-reversing substitution
\(\lambda=e^{-ik_y}\).

\emph{Stable solutions.} Apply Proposition~\ref{prop:linear-pencil} on \(X=\M\) to the companion pencil
\(\mathbb{S}(p,\lambda)=\lambda\mathbb{V}(k_x)-\mathbb{A}(p)\). By
\eqref{eq:pencil-schur}, at \(E=E_-\) we have
\(\det\mathbb{S}(k_x,E_-,\lambda)=\lambda^N\det(H(k_x,k_y)-E_- I_N)\), whose
second factor is strictly positive. Hence
\[
  \rank\Pi_<(k_x,E_-)=\wind_{|\lambda|=1}\det\mathbb{S}(k_x,E_-,\lambda)=N.
\]
For each fixed \(k_x\in\T\), the domain \(\C\setminus\Sigma_{\mathrm{bulk}}(k_x)\)
is connected (as the complement of a compact subset of \(\R\)), and
\(\det\mathbb{S}(k_x,E,\lambda)\) is continuous and nonvanishing on
\(|\lambda|=1\) by \eqref{eq:pencil-schur}. Hence the integer-valued winding
number \(\rank\Pi_<(k_x,E)=\wind_{|\lambda|=1}\det\mathbb{S}(k_x,E,\lambda)\)
is constant and equals \(N\) throughout \(\C\setminus\Sigma_{\mathrm{bulk}}(k_x)\).
In particular, \(\mathcal{V}_<=\Ran\Pi_<\) has constant rank \(N\) on \(\M\).

By Proposition~\ref{prop:linear-pencil}(ii),
\(\Ran\Pi_<(k_x,E)\) consists precisely of the initial pairs
\(\boldsymbol{\Psi}_1=(\boldsymbol{\psi}_2,\boldsymbol{\psi}_1)^{\mathrm{T}}\)
of \(\ell^2\)-solutions \((\boldsymbol{\Psi}_n)_{n\ge 1}\) of
\eqref{eq:descriptor-rec}. The lower block row of \eqref{eq:descriptor-rec}
requires the first component of \(\boldsymbol{\Psi}_n\) to equal the
second component of \(\boldsymbol{\Psi}_{n+1}\)
(\(\mathcal{P}_2\boldsymbol{\Psi}_{n+1}=\mathcal{P}_1\boldsymbol{\Psi}_n\)).
We therefore set
\(\boldsymbol{\psi}_n:=\mathcal{P}_2\boldsymbol{\Psi}_n\).
Thus \(U(k_x,E)\) identifies \(\mathcal V_<(p)\), the stable subspace
that forms the fiber of \(\mathcal V_<\) at \(p=(k_x,E)\), with the space
of square-summable solutions of \eqref{eq:bulk-rec} for \(n\ge2\).
Its inverse map restricts the wave function to the first two layers.
In local frames holomorphic in \(E\), \(U\) is smooth in \(k_x\) and holomorphic in \(E\).
Proposition~\ref{prop:linear-pencil}(iii) then gives
\[
  c_1(\mathcal{V}_<)
  = \frac{1}{(2\pi i)^2}\int_{\M\times\{|\lambda|=1\}}\omega_3(\mathbb{S}^{-1})
  = -\frac{1}{(2\pi i)^2}\int_{\T^3_\lambda}\omega_3(\mathbb{S}^{-1}),
\]
where the minus sign swaps \(\Gamma_E\) and \(\{|\lambda|=1\}\).

\emph{Comparison.} On \(\T^3_\lambda\) (where \(|\lambda|=1\)), the inverse of the
Schur factorization \eqref{eq:pencil-schur} reads
\[
  \mathbb{S}(p,\lambda)^{-1}
  = \begin{pmatrix}I_N & 0\\ \lambda^{-1}I_N & I_N\end{pmatrix}
    \begin{pmatrix}-G(k_x,\lambda,E) & 0\\ 0 & \lambda^{-1}I_N\end{pmatrix}
    \begin{pmatrix}I_N & -\lambda^{-1}V(k_x)^\dagger\\ 0 & I_N\end{pmatrix}.
\]
The two triangular factors depend only on \((k_x,\lambda)\), and the second
diagonal block \(\lambda^{-1}I_N\) depends only on \(\lambda\). By
Lemma~\ref{lem:PW}(i)--(iii),
\(\int_{\T^3_\lambda}\omega_3(\mathbb{S}^{-1})
  = \int_{\T^3_\lambda}\omega_3(-G)
  = \int_{\T^3_\lambda}\omega_3(G)\)
(since \(-I_N\) is constant), which establishes \eqref{eq:chern-equality}.
\end{proof}

Section~\ref{subsec:qwz-frames} constructs explicit local frames of the
stable bundle for the Qi--Wu--Zhang model, whose hopping matrix is
singular at every momentum.

\section{The Boundary Determinant and Spectral Flow}
\label{sec:boundary-proof}

Having identified \(c_1(\mathcal V_<)\) with \(C_{\mathrm{bulk}}\), we now
relate the stable bundle to the edge spectrum and the spectral flow of
\(\widehat H_+(\cdot)-E_F\). We first formulate the first-layer equation as a
bundle morphism \(\mathcal B:\mathcal V_<\to\M\times\C^N\), whose determinant
defines a global section \(s\) of \(\mathcal L=(\det\mathcal V_<)^*\)
vanishing precisely at the Fermi-level edge states
(Section~\ref{subsec:boundary-map}). A local factorization of the boundary
matrix gives the vanishing order in energy and the sign at simple crossings.
A generic first-layer perturbation leaves \(\mathcal V_<\) and \(\mathcal L\)
unchanged. We use it to prove the global equality \eqref{eq:main-bec} via
the Poincar\'e--Hopf theorem and to derive the interval winding formula
in Proposition~\ref{prop:interval-flow}, which gives the local index at
every isolated crossing.

\subsection{The boundary map and its determinant}
\label{subsec:boundary-map}

For any \((k_x,E)\in\mathcal{D}\)
and \(\boldsymbol{v}=(\boldsymbol{\psi}_2,\boldsymbol{\psi}_1)^{\mathrm{T}}\in\mathcal{V}_<(k_x,E)\),
the reconstructed sequence \(\Psi=U(k_x,E)\boldsymbol{v}\in\mathscr{H}_+\)
solves \((\widehat{H}_+(k_x)-E)\Psi=0\) in layers \(n\ge 2\), while at
\(n=1\), \eqref{eq:intro-halfspace} gives
\[
  \bigl((\widehat{H}_+(k_x)-E)U(k_x,E)\boldsymbol{v}\bigr)_1
  = \bigl(H_0(k_x)+B(k_x)-EI_N\bigr)\boldsymbol{\psi}_1 + V(k_x)\boldsymbol{\psi}_2.
\]
We therefore define the linear map
\(\mathcal{B}_{k_x,E}:\mathcal{V}_<(k_x,E)\to\C^N\) by
\[
  \mathcal{B}_{k_x,E}\binom{\boldsymbol{\psi}_2}{\boldsymbol{\psi}_1}
  := \bigl(E I_N - H_0(k_x) - B(k_x)\bigr)\boldsymbol{\psi}_1
     - V(k_x)\boldsymbol{\psi}_2,
\]
inducing a smooth bundle morphism
\(\mathcal{B}:\mathcal{V}_<\to\M\times\C^N\), such that
\begin{equation}
  \bigl(\widehat{H}_+(k_x)-E\bigr)U(k_x,E)\boldsymbol{v}
  = -\mathcal{I}_1 \mathcal{B}_{k_x,E}\boldsymbol{v},
  \qquad \boldsymbol{v}\in\mathcal{V}_<(k_x,E).
  \label{eq:b-residual}
\end{equation}
Thus \(\mathcal{B}_{k_x,E}\boldsymbol{v}=0\) holds precisely when
\(\boldsymbol{\psi}_1\) and \(\boldsymbol{\psi}_2\) satisfy the first-layer
equation \((\widehat{H}_+(k_x)\Psi)_1=E\boldsymbol{\psi}_1\).

Geometrically, \(\mathcal{B}_{k_x,E}(\boldsymbol{\psi}_2,\boldsymbol{\psi}_1)^{\mathrm{T}}=0\)
says that the canonical boundary datum
\(\bigl(\boldsymbol{\psi}_1,(EI_N-H_0)\boldsymbol{\psi}_1-V\boldsymbol{\psi}_2\bigr)\)
lies in the graph \(\{(\boldsymbol{w},B(k_x)\boldsymbol{w}):\boldsymbol{w}\in\C^N\}\)
of \(B(k_x)\). This graph condition is the singular-hopping analogue of the
Lagrangian graph intersection in \cite{AvilaSchulzBaldesVillegasBlas2013}.

Since \(\M\times\C^N\) is trivial with its standard complex volume form,
the top exterior power \(s:=\det\mathcal{B}=\bigwedge^N\mathcal{B}\) is a smooth global section
of the dual determinant line bundle
\begin{equation}
  \mathcal{L} := (\det\mathcal{V}_<)^*,
  \qquad
  c_1(\mathcal{L}) = -c_1(\mathcal{V}_<).
  \label{eq:det-line}
\end{equation}
Write a local frame of \(\mathcal V_<\) as
\(\Phi=\binom{X_2}{X_1}\in\C^{2N\times N}\). On \(\M\) we take
\(\Phi\) smooth. At fixed \(k_x\) we may instead choose it holomorphic
in \(E\) on a disk in \(\C\setminus\Sigma_{\mathrm{bulk}}(k_x)\).
In this frame, the \(N\times N\) boundary matrix is
\begin{equation}
  \Theta_\Phi(k_x,E) := \mathcal{B}_{k_x,E}\Phi(k_x,E)
  = \bigl(EI_N-H_0(k_x)-B(k_x)\bigr)X_1(k_x,E) - V(k_x)X_2(k_x,E).
  \label{eq:local-det}
\end{equation}
Its determinant \(\phi_\Phi(k_x,E):=\det\Theta_\Phi(k_x,E)\) represents
\(s\) on \(\M\) in the induced frame of \(\mathcal L\). A change of
frame \(\Phi\mapsto\Phi\mathcal{G}\), with \(\mathcal{G}\) smooth and \(\GL_N(\C)\)-valued,
multiplies \(\phi_\Phi\) by \(\det\mathcal{G}\ne0\). By \eqref{eq:b-residual} and
Proposition~\ref{prop:stable-equals-bulk},
\begin{equation}
  \bigl(\widehat{H}_+(k_x)-E\bigr)U(k_x,E)\Phi(k_x,E)\boldsymbol{c}
  = -\mathcal{I}_1\Theta_\Phi(k_x,E)\boldsymbol{c}
  \qquad (\boldsymbol{c}\in\C^N),
  \label{eq:local-residual}
\end{equation}
and \(U(k_x,E)\circ\Phi(k_x,E)\) restricts to an isomorphism
\(\ker\Theta_\Phi(k_x,E)\xrightarrow{\cong}\ker(\widehat{H}_+(k_x)-E)\).
Because \(\widehat{H}_+(k_x)\) is self-adjoint and
\(E_-<\inf_{k_x}\inf\spec\widehat{H}_+(k_x)\), the zero set \(Z(s)\) on \(\M\)
lies entirely on the circle \(\T_{k_x}\times\{E_F\}\) and consists
precisely of all \((k_x,E_F)\) with \(E_F\in\spec\widehat{H}_+(k_x)\).

Section~\ref{subsec:qwz-zero} illustrates how the boundary section
distinguishes a genuine edge eigenvalue from an apparent zero caused
by the degeneration of a local frame.

\subsection{Local factorization and the sign of a simple crossing}
To relate the local behavior of the boundary determinant to the spectrum of
\(\widehat H_+(k_x)\), we first observe that every eigenspace lying in a spectral gap is
determined uniquely by its amplitude on the first layer. This injectivity is
used both in the local factorization below and in the genericity argument of
the next subsection.

\begin{lemma}[First-layer injectivity]
\label{lem:first-layer-injectivity}
For every \(k_x\in\T\), every real \(E\notin\Sigma_{\mathrm{bulk}}(k_x)\), and
every Hermitian matrix \(B(k_x)\in\Herm(N)\), the first-layer evaluation
\(\mathcal{I}_1^\dagger:\Psi\mapsto\boldsymbol{\psi}_1\) is injective on
\(\ker(\widehat{H}_+(k_x)-E)\).
\end{lemma}
\begin{proof}
Suppose \(\boldsymbol{\psi}_1=0\). The equation at \(n=1\) then reads
\(V(k_x)\boldsymbol{\psi}_2=0\). Extend \(\Psi\) by zero to \(n\le 0\).
The boundary potential annihilates \(\boldsymbol{\psi}_1\), and the bulk
equation at \(n=0\) holds because \(V\boldsymbol{\psi}_1=0\).
The extension is therefore a full-line eigenvector unless it vanishes.
Since \(E\notin\spec\widehat H(k_x)\), it must vanish.
\end{proof}

Up to a nonvanishing factor, the boundary determinant is locally the
characteristic polynomial of the restriction of the edge Hamiltonian
to the Riesz spectral subspace associated with \(E_0\).

\begin{lemma}[Local factorization]
\label{lem:local-factorization}
Let \(E_0\in\R\setminus\Sigma_{\mathrm{bulk}}(k_0)\) be an eigenvalue
of \(\widehat H_+(k_0)\) of
multiplicity \(r\). Near \(k_0\), let \(H_{\mathrm{eff}}(k_x)\) be the
Hermitian \(r\times r\) matrix of the restriction of \(\widehat H_+(k_x)\) to
the Riesz spectral subspace associated with \(E_0\), in a smooth orthonormal frame.
Then, for any smooth local frame \(\Phi\) of \(\mathcal V_<\) near \((k_0,E_0)\),
\begin{equation}
  \phi_\Phi(k_x,E)=\alpha(k_x,E)\det\bigl(EI_r-H_{\mathrm{eff}}(k_x)\bigr),
  \qquad \alpha(k_x,E)\ne 0,
  \label{eq:local-factor}
\end{equation}
with \(\alpha\) smooth. If \(\Phi\) is smooth in \(k_x\) and holomorphic in \(E\), the
factor \(\alpha\) has the same regularity.
\end{lemma}

Thus \(\det\bigl(EI_r-H_{\mathrm{eff}}(k_x)\bigr)=0\), known as the
\emph{secular equation}, locally determines the edge dispersion curve.
For \(r=1\), the factorization reads
\(\phi_\Phi(k_x,E)=\alpha(k_x,E)(E-E_{\mathrm{edge}}(k_x))\), where
\(E_{\mathrm{edge}}(k_x)=H_{\mathrm{eff}}(k_x)\) is the simple eigenvalue branch near \(E_0\).

\begin{proof}
Choose a circle isolating \(E_0\) in \(\spec\widehat H_+(k_0)\). Its Riesz projection has
constant rank \(r\) for \(k_x\) near \(k_0\). Let
\(\Xi(k_x):\C^r\to\mathscr H_+\) be a smooth orthonormal frame of its
range, so \(H_{\mathrm{eff}}=\Xi^\dagger\widehat H_+\Xi\) and
\(H_{\mathrm{eff}}(k_0)=E_0I_r\). A local frame \(\Phi\) with the stated regularity is
obtained by applying \(\Pi_<(k_x,E)\) to a basis at \((k_0,E_0)\).

Write \(W_\Phi=U\Phi\). Since
\(\Xi^\dagger\widehat H_+=H_{\mathrm{eff}}\Xi^\dagger\), projecting the residual
identity \eqref{eq:local-residual} onto this Riesz spectral subspace yields
\[
  \Xi^\dagger\mathcal{I}_1\Theta_\Phi=(EI_r-H_{\mathrm{eff}})\Xi^\dagger W_\Phi.
\]
By Lemma~\ref{lem:first-layer-injectivity}, \(\Xi^\dagger\mathcal{I}_1\)
has \(r\) independent rows at \(k_0\). Complete them by a fixed matrix
\(C\) of \(N-r\) rows so that \(L\) below is invertible near \(k_0\).
Then
\begin{equation}
  L\Theta_\Phi=
  \begin{pmatrix}EI_r-H_{\mathrm{eff}}&0\\0&I_{N-r}\end{pmatrix}M,
  \qquad
  L=\binom{\Xi^\dagger\mathcal{I}_1}{C},\qquad
  M=\binom{\Xi^\dagger W_\Phi}{C\Theta_\Phi}.
  \label{eq:local-fact-mat}
\end{equation}
When \(r=N\), the complementary block \(I_{N-r}\) is absent and its
determinant is understood to be \(1\).
To check invertibility of \(M\) at \((k_0,E_0)\), suppose
\(M\boldsymbol c=0\). Equation~\eqref{eq:local-fact-mat} gives
\(L\Theta_\Phi\boldsymbol c=0\), hence \(\Theta_\Phi\boldsymbol c=0\) since
\(L\) is invertible. Thus \(W_\Phi\boldsymbol c\) belongs to
\(\Ran\Xi\) by \eqref{eq:local-residual}, and it is orthogonal to that
space by the first row block of \(M\). Therefore \(W_\Phi\boldsymbol c=0\).
The reconstruction is injective, so \(\boldsymbol c=0\).
Taking determinants now gives \eqref{eq:local-factor} with
\(\alpha=\det M/\det L\), nonzero after shrinking the neighborhood.
\end{proof}

\begin{figure}[H]
\centering
\begin{tikzpicture}[>=Stealth,font=\small]
\begin{scope}
  \draw[->,gray] (-1.75,0)--(1.75,0) node[right] {\(\delta k_x\)};
  \draw[->,gray] (0,-1.25)--(0,1.45) node[above] {\(t\)};
  \draw[stableblue,thick,postaction={decorate},
    decoration={markings,mark=at position 0.14 with {\arrow{>}},
    mark=at position 0.64 with {\arrow{>}}}] (0,0) circle (0.9);
  \fill (0,0) circle (1.6pt);
  \node[align=center] at (0,-1.8) {positive loop around\\\(p_F=(k_F,E_F)\)};
\end{scope}
\draw[->,thick] (2.3,0.3)--(5.3,0.3);
\node[align=center] at (3.8,0.85) {\(\gamma^{-1}(d\phi)_{p_F}=-v_F\,dk_x + i R\,dt\)\\
  \(v_F>0,\quad R>0\)};
\begin{scope}[xshift=7.8cm]
  \draw[->,gray] (-1.75,0)--(1.75,0) node[right] {\(\operatorname{Re}(\gamma^{-1}\phi)\)};
  \draw[->,gray] (0,-1.25)--(0,1.45) node[above] {\(\operatorname{Im}(\gamma^{-1}\phi)\)};
  \draw[boundaryred,thick,postaction={decorate},
    decoration={markings,mark=at position 0.14 with {\arrow{<}},
    mark=at position 0.64 with {\arrow{<}}}] (0,0) ellipse (1.25 and 0.8);
  \fill (0,0) circle (1.6pt);
  \node[align=center] at (0,-1.8) {clockwise image\\\(\ind_{p_F}(s)=-1\)};
\end{scope}
\end{tikzpicture}
\caption{At a simple upward crossing (\(v_F>0\)), the linearized section maps
a counterclockwise loop around \(p_F\) to a clockwise loop around the
origin. The index is \(-1\).}
\label{fig:crossing-sign}
\end{figure}
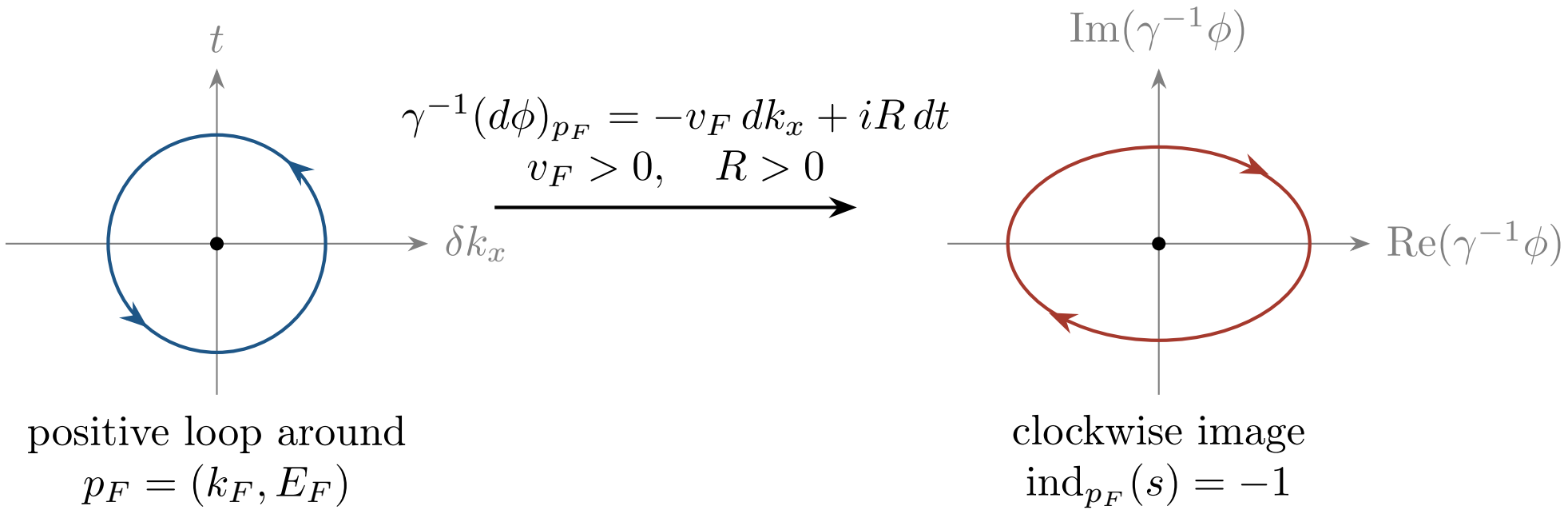

\noindent\emph{Sign at a simple crossing.}
For \(r=1\), put \(\phi:=\phi_\Phi\); \eqref{eq:local-factor} gives
\(\partial_E\phi(k_0,E_0)=\alpha(k_0,E_0)\ne 0\).
At a simple crossing \(p_F=(k_F,E_F)\) at the Fermi level, put
\(\gamma=\alpha(p_F)\). In the oriented coordinates \((k_x,t)\) with
\(E(t)=c+Re^{it}=E_F+iRt+O(t^2)\), we obtain
\[
  (d\phi)_{p_F}=\gamma(-v_F\,dk_x+iR\,dt).
\]
The real Jacobian determinant is \(-|\gamma|^2Rv_F\).
Thus \eqref{eq:regular-index} gives
\(\ind_{p_F}(s)=-\sgn v_F\) (Figure~\ref{fig:crossing-sign}).

\subsection{The global equality}
To apply the Poincar\'e--Hopf theorem to the boundary section, we first
perturb the first-layer potential \(B(k_x)\) by a small constant Hermitian
matrix so that all crossings at \(E_F\) become simple. Because the bulk
Hamiltonian is unchanged, both the stable bundle \(\mathcal V_<\) and its dual
determinant line \(\mathcal L\) remain fixed along the perturbation.

\begin{lemma}[Generic crossings at fixed energy]
\label{lem:sard-genericity}
For any \(\varepsilon>0\), almost every \(Y\in\Herm(N)\) (in Lebesgue
measure on \(\Herm(N)\cong\R^{N^2}\)) with \(\|Y\|<\varepsilon\) has
the property that the perturbed family
\[
  \widehat{H}_+^Y(k_x) := \widehat{H}_+(k_x) + \mathcal{I}_1 Y\mathcal{I}_1^\dagger
\]
satisfies the simple-crossing condition at \(E_F\).
\end{lemma}
\begin{proof}
Let \(\mathcal N_r\subset\T\times\Herm(N)\) consist of the pairs
\((k_x,Y)\) for which \(E_F\) is an eigenvalue of
\(\widehat H_+^Y(k_x)\) of multiplicity exactly \(r\ge 1\).
By Lemma~\ref{lem:first-layer-injectivity} we need only consider \(r\le N\).

\emph{Dimension of the multiplicity strata.}
Near a point \((k_0,Y_0)\in\mathcal N_r\), choose a smooth orthonormal
frame \(\Xi(k_x,Y)\) for the rank-\(r\) Riesz spectral subspace
associated with \(E_F\) as in Lemma~\ref{lem:local-factorization}, and set
\[
  H_{\mathrm{eff},Y}(k_x):=\Xi^\dagger\widehat H_+^Y(k_x)\Xi.
\]
All remaining eigenvalues of \(\widehat H_+^Y(k_x)\) stay outside the
isolating contour, and \(H_{\mathrm{eff},Y}(k_x)\) is Hermitian; hence
\(E_F\) has multiplicity \(r\) near \((k_0,Y_0)\) if and only if
\(H_{\mathrm{eff},Y}(k_x)=E_F I_r\). Thus \(\mathcal N_r\) is locally the zero
set of \(H_{\mathrm{eff},Y}(k_x)-E_F I_r\).
For any tangent direction \(\dot Y\in\Herm(N)\), let
\[
  D_Y H_{\mathrm{eff},Y}[\dot Y]
  := \left.\frac{d}{d\tau}\right|_{\tau=0} H_{\mathrm{eff},Y+\tau\dot Y}(k_x)
\]
denote the directional derivative of \(H_{\mathrm{eff},Y}(k_x)\) with respect
to \(Y\). On \(\mathcal N_r\) we have \((\widehat H_+^Y-E_F)\Xi=0\) and
\(\Xi^\dagger(\widehat H_+^Y-E_F)=0\), so both terms involving
derivatives of the frame vanish when we differentiate
\(\Xi^\dagger(\widehat H_+^Y-E_F)\Xi\), giving
\[
  D_Y H_{\mathrm{eff},Y}[\dot Y]=\Lambda^\dagger\dot Y\Lambda,
  \qquad \Lambda=\mathcal{I}_1^\dagger\Xi.
\]
By Lemma~\ref{lem:first-layer-injectivity}, \(\Lambda\) has full column
rank, so \(\Lambda^+:=(\Lambda^\dagger\Lambda)^{-1}\Lambda^\dagger\)
satisfies \(\Lambda^+\Lambda=I_r\). For every \(A\in\Herm(r)\), choosing
\(\dot Y=(\Lambda^+)^\dagger A\Lambda^+\) gives
\(D_Y H_{\mathrm{eff},Y}[\dot Y]=A\). Thus the map
\((k_x,Y)\mapsto H_{\mathrm{eff},Y}(k_x)-E_F I_r\) is a submersion at each
zero. Since \(\dim_\R\Herm(r)=r^2\), the regular value theorem gives
\(\mathcal N_r\) real codimension \(r^2\) in \(\T\times\Herm(N)\), hence
\[
  \dim_\R\mathcal N_r=1+N^2-r^2.
\]

\emph{Projection to the perturbation.}
Apply Sard's theorem \cite[Chapter~1, Section~7 and Appendix~1]{GuilleminPollack1974}
to \(\mathcal{P}_Y:\mathcal N_r\to\Herm(N)\), \(\mathcal{P}_Y(k_x,Y)=Y\).
For \(r\ge 2\) the domain has dimension less than \(N^2\), so its entire
image has measure zero. For \(r=1\) the dimensions agree, and
\(H_{\mathrm{eff},Y}(k_x)\) is scalar and equals the simple eigenvalue branch
\(E_{\mathrm{edge}}(k_x)\).
The derivative of \(\mathcal{P}_Y\) has a nonzero kernel precisely
when the momentum direction is tangent to \(\mathcal N_1\), that is, when
\(\partial_{k_x}H_{\mathrm{eff},Y}=v_F=0\). Its critical values also have measure zero.
Outside this finite union of null sets every crossing is simple.
\end{proof}

\begin{proof}[Proof of Theorem~\ref{thm:main}\textup{(a)}]
Proposition~\ref{prop:stable-equals-bulk} gives the stable bundle and the
first equality in \eqref{eq:main-bec}. Choose \(Y\) as in
Lemma~\ref{lem:sard-genericity} with
\[
  \|Y\|<\inf_{k_x\in\T}\inf\spec\widehat H_+(k_x)-E_-.
\]
The right-hand side is positive by \eqref{eq:E-minus}. Along the path
\(B+uY\), \(0\le u\le 1\), the essential gap stays open and \(E_-\)
remains below the spectrum. The stable bundle and its dual determinant
line \(\mathcal L\) are independent of \(u\).

\Needspace{11\baselineskip}
For \(B+Y\) the boundary map and its determinant section are
\[
  \mathcal{B}^Y_{k_x,E}=\mathcal{B}_{k_x,E}-Y\mathcal{P}_2|_{\mathcal V_<(k_x,E)},
  \qquad s^Y=\det\mathcal{B}^Y,
\]
defining a smooth section of \(\mathcal L\).
The zeros of the perturbed section \(s^Y\) are isolated and form a
closed subset of the compact torus, hence are finite.
Choosing a local frame \(\Phi\) of \(\mathcal V_<\) near each zero, we combine
\eqref{eq:det-line} and \eqref{eq:poincare-hopf} with the sign formula for simple
crossings to obtain
\[
  -c_1(\mathcal V_<)=c_1(\mathcal L)
   =\sum_{p_F\in Z(s^Y)}\ind_{p_F}(s^Y)
   =-\sum_{k_F}\sgn v_F
   =-\SF(\widehat H_+^Y(\cdot)-E_F).
\]
Homotopy invariance of spectral flow now gives \eqref{eq:main-bec} for \(B\).
\end{proof}

\subsection{Multiplicity and isolated crossings}
We return to the boundary section \(s\) for the original potential \(B(k_x)\).

\begin{proof}[Proof of Theorem~\ref{thm:main}\textup{(b)}]
Section~\ref{subsec:boundary-map} identifies the zero set. At fixed
\(k_0\), \(H_{\mathrm{eff}}(k_0)=E_0I_r\) in \eqref{eq:local-factor}, so
\[
  \phi_\Phi(k_0,E)=\alpha(k_0,E)(E-E_0)^r.
\]
Any other holomorphic frame multiplies this expression by a holomorphic
unit, so the order of vanishing is \(r\).
\end{proof}

To prove part~\textup{(c)}, we first compute the spectral flow on a momentum
interval, allowing for nonisolated crossings such as flat segments at \(E_F\).

\begin{proposition}[Spectral flow on a momentum interval]
\label{prop:interval-flow}
Let \(J_0=[k_-,k_+]\) be a closed arc of the momentum circle, oriented
by increasing \(k_x\), with \(E_F\notin\spec\widehat H_+(k_\pm)\).
In the coordinates \((k_x,t)\), set \(\Omega=J_0\times[-\tau,\tau]\)
with \(0<\tau<\pi\). In any trivialization of \(\mathcal L\) over \(\Omega\),
\[
  \wind_{\partial\Omega}s
  =-\SF\bigl(\widehat H_+(\cdot)-E_F;J_0\bigr),
\]
where the spectral flow is defined by \eqref{eq:sf-def} using a partition of \(J_0\).
\end{proposition}
\begin{proof}
Since \(\Omega\) is contractible, \(\mathcal L|_\Omega\) is trivial and
any change of frame has zero winding on \(\partial\Omega\).
The crossing set in \((k_-,k_+)\) is compact, and its points need not be
isolated. Choose a smooth cutoff \(\chi\) supported in the interior of
\(J_0\), with \(\chi=1\) on an open neighborhood \(\mathcal{U}\) of all
crossings in \(J_0\). For \(Y\in\Herm(N)\) and \(0\le u\le 1\), let
\[
  \widehat H_+^{u\chi Y}(k_x)
  := \widehat H_+(k_x)+u\chi(k_x)\mathcal{I}_1 Y\mathcal{I}_1^\dagger
\]
be the half-space operator with boundary potential \(B(k_x)+u\chi(k_x)Y\), and
let \(s^{u\chi Y}:=\det\mathcal{B}^{u\chi Y}\) be the corresponding
determinant section of \(\mathcal{L}\), where
\(\mathcal{B}^{u\chi Y}_{k_x,E}
  :=\mathcal{B}_{k_x,E}-u\chi(k_x)Y\mathcal{P}_2|_{\mathcal V_<(k_x,E)}\)
as in the proof of Theorem~\ref{thm:main}\textup{(a)}.
For sufficiently small \(Y\) as in Lemma~\ref{lem:sard-genericity},
\(\widehat H_+^{\chi Y}\) has only simple crossings in \(\mathcal{U}\) (where
\(\chi=1\)) and, by compactness, none on \(J_0\setminus\mathcal{U}\).

The homotopy \(B+u\chi Y\), \(0\le u\le 1\), fixes both endpoints (since
\(\chi(k_\pm)=0\)) and hence preserves the spectral flow along \(J_0\)
(Section~\ref{sec:spectral-flow}). On \(\partial\Omega\), \(E(t)\) is nonreal
for \(0<|t|\le\tau\), while at \(k_x=k_\pm\) the operator equals
\(\widehat H_+(k_\pm)\) and avoids \(E_F\); thus \(s^{u\chi Y}\) never
vanishes on \(\partial\Omega\), so its winding is also unchanged.
At \(u=1\), additivity of winding and the sign formula for simple crossings give
\[
  \wind_{\partial\Omega}s^{\chi Y}
  =\sum_{p_F\in Z(s^{\chi Y})\cap\Omega}\ind_{p_F}(s^{\chi Y})
  =-\sum_{k_F\in J_0}\sgn v_F
  =-\SF\bigl(\widehat H_+^{\chi Y}(\cdot)-E_F;J_0\bigr).
\]
The identity thus holds at \(u=0\) as well.
\end{proof}

\begin{proof}[Proof of Theorem~\ref{thm:main}\textup{(c)}]
Choose \(J_0\) as in \eqref{eq:local-sf} around the isolated crossing \(k_0\).
Since \(p_0=(k_0,E_F)\) is the only zero in \(\Omega\),
Proposition~\ref{prop:interval-flow} gives
\[
  \ind_{p_0}(s)=\wind_{\partial\Omega}s
  =-\SF_{\mathrm{loc}}\bigl(\widehat H_+(\cdot)-E_F;k_0\bigr).
  \qedhere
\]
\end{proof}

\section{Beyond Nearest-Neighbor Hopping}
\label{sec:finite-range}

In this section, we extend the half-space bulk--edge correspondence beyond
nearest-neighbor models and first-layer boundary potentials. For smooth
finite-range hopping with a boundary term supported on a finite strip,
supercell grouping reduces the system unitarily to the nearest-neighbor form
of Theorem~\ref{thm:main}, preserving the global equality as well as all
local multiplicity and index formulas (Corollary~\ref{cor:finite-range}). For
general continuous bulk symbols with compact self-adjoint boundary
perturbations, uniform approximation by finite-range symbols yields the global
spectral-flow equality (Corollary~\ref{cor:infinite-range}).

\subsection{Finite-range hopping with finitely-supported boundary potentials}

Let \(H_0(k_x)\in\Herm(N)\) and \(V_\ell(k_x)\in\C^{N\times N}\)
(\(1\le\ell\le m\)) be smooth \(2\pi\)-periodic matrices, with bulk Bloch
Hamiltonian
\begin{equation}
  H^{(m)}(k_x,k_y)
  = H_0(k_x) + \sum_{\ell=1}^{m}
    \bigl(V_\ell(k_x)e^{-i\ell k_y} + V_\ell(k_x)^\dagger e^{i\ell k_y}\bigr).
  \label{eq:finite-bloch}
\end{equation}
Let \(\widehat{H}_+^{(m)}(k_x)\) be the half-space truncation of the
corresponding bulk operator to \(\mathscr{H}_+=\ell^2(\Z_+;\C^N)\) with a
hard-wall boundary condition, plus any smooth periodic Hermitian boundary term
\(B(k_x)\in\Herm(m_B N)\) supported on the first \(m_B\ge 1\) layers. To
reduce this model to nearest-neighbor form, we use \emph{supercell grouping}:
we group blocks of \(m':=\max(m,m_B)\) consecutive layers into an enlarged
unit cell of \(\widetilde{N}:=m'N\) orbitals, so that range-\(m\) hopping
couples only adjacent supercells and the \(m_B\)-layer boundary term lies
inside the first supercell.

Setting \(V_\ell(k_x):=0\) for
\(m<\ell\le m'\), define the unitary supercell-grouping map
\(\widehat{\mathscr{P}}_{m'}:\ell^2(\Z_+;\C^N)\to\ell^2(\Z_+;\C^{\widetilde{N}})\)
by
\[
  (\widehat{\mathscr{P}}_{m'}\Psi)_j
  := \begin{pmatrix}\boldsymbol{\psi}_{(j-1)m'+1}\\ \vdots\\
       \boldsymbol{\psi}_{jm'}\end{pmatrix}\in\C^{\widetilde{N}},
  \qquad j\ge 1.
\]
Then
\(\widehat{H}_{+,\mathrm{sc}}(k_x)
  :=\widehat{\mathscr{P}}_{m'}\widehat{H}_+^{(m)}(k_x)\widehat{\mathscr{P}}_{m'}^\dagger\)
has the nearest-neighbor form \eqref{eq:intro-halfspace} with boundary matrix
\(B_{\mathrm{sc}}(k_x)=B(k_x)\oplus 0_{(m'-m_B)N}\in\Herm(\widetilde{N})\) at
supercell \(j=1\) and \(N\times N\) block coefficients (\(1\le a,b\le m'\))
\begin{equation}
  \bigl(H_{0,\mathrm{sc}}(k_x)\bigr)_{ab}
  := \begin{cases}
       H_0(k_x), & a=b,\\
       V_{b-a}(k_x), & a<b,\\
       V_{a-b}(k_x)^\dagger, & a>b,
     \end{cases}
  \qquad
  \bigl(V_{\mathrm{sc}}(k_x)\bigr)_{ab}
  := \begin{cases}
       V_{m'+b-a}(k_x), & b\le a,\\
       0, & b>a.
     \end{cases}
  \label{eq:supercell-blocks}
\end{equation}
With supercell momentum \(\tilde{k}_y\in\T\), the supercell Bloch Hamiltonian is
\(H_{\mathrm{sc}}(k_x,\tilde{k}_y)
  :=V_{\mathrm{sc}}(k_x)^\dagger e^{i\tilde{k}_y}
    +H_{0,\mathrm{sc}}(k_x)+V_{\mathrm{sc}}(k_x)e^{-i\tilde{k}_y}\).

\begin{lemma}[Folding invariance via covering pullback]
\label{lem:folding-pullback}
Suppose that \(E_F\) lies in a common spectral gap of \(H^{(m)}\).
Let \(P(k_x,k_y)\) and \(P_{\mathrm{sc}}(k_x,\tilde{k}_y)\) be the occupied
spectral projections of \(H^{(m)}(k_x,k_y)\) in \eqref{eq:finite-bloch} and
\(H_{\mathrm{sc}}(k_x,\tilde{k}_y)\) below \(E_F\), respectively. Then
\(H_{\mathrm{sc}}\) has the same bulk spectral gap as \(H^{(m)}\), and
\(c_1(\Ran P_{\mathrm{sc}})=c_1(\Ran P)=C_{\mathrm{bulk}}\).
\end{lemma}
\begin{proof}
Let \(\mathcal{C}_{m'}:\BZ\to\BZ\) be the degree-\(m'\) covering map
\(\mathcal{C}_{m'}(k_x,q):=(k_x,m'q)\), and let \(\mathcal{T}_r:\BZ\to\BZ\) be
the translation map \(\mathcal{T}_r(k_x,q):=(k_x,q+2\pi r/m')\) for
\(0\le r\le m'-1\).
Define the unitary \(\widetilde{N}\times\widetilde{N}\) matrix \(U_{\mathrm{F}}(q)\)
with \(N\times N\) blocks
\[
  \bigl(U_{\mathrm{F}}(q)\bigr)_{ar}
  := (m')^{-1/2}e^{-i(a-1)(q+2\pi r/m')}I_N
  \qquad (1\le a\le m',\ 0\le r\le m'-1),
\]
which is smooth and \(2\pi\)-periodic in \(q\). Direct block multiplication
using \eqref{eq:supercell-blocks} yields
\[
  U_{\mathrm{F}}(q)^\dagger H_{\mathrm{sc}}\bigl(k_x,m'q\bigr)U_{\mathrm{F}}(q)
  = \bigoplus_{r=0}^{m'-1} H^{(m)}\Bigl(k_x,q+\frac{2\pi r}{m'}\Bigr).
\]
This identifies the bulk spectral gap and gives
\(U_{\mathrm{F}}(q)^\dagger P_{\mathrm{sc}}(k_x,m'q)U_{\mathrm{F}}(q)
  =\bigoplus_{r=0}^{m'-1}P(k_x,q+2\pi r/m')\).
Because \(U_{\mathrm{F}}(q)\) is globally defined and periodic on \(\BZ\),
conjugation by \(U_{\mathrm{F}}(q)\) induces a smooth bundle isomorphism
\[
  \mathcal{C}_{m'}^*\bigl(\Ran P_{\mathrm{sc}}\bigr)
  \cong \bigoplus_{r=0}^{m'-1} \mathcal{T}_r^*\bigl(\Ran P\bigr),
\]
where \(\mathcal{C}_{m'}^*(\Ran P_{\mathrm{sc}})=\Ran(P_{\mathrm{sc}}\circ\mathcal{C}_{m'})\)
and \(\mathcal{T}_r^*(\Ran P)=\Ran(P\circ\mathcal{T}_r)\) are the pullback
bundles defined in Section~\ref{subsec:conventions}. Since \(\mathcal{C}_{m'}\)
is an orientation-preserving \(m'\)-sheeted covering and each translation
\(\mathcal{T}_r\) is an orientation-preserving diffeomorphism, we have
\(\deg\mathcal{C}_{m'}=m'\) and \(\deg\mathcal{T}_r=1\). Applying
\eqref{eq:chern-props} therefore gives
\(m'\,c_1(\Ran P_{\mathrm{sc}})=m'\,c_1(\Ran P)\),
whence \(c_1(\Ran P_{\mathrm{sc}})=C_{\mathrm{bulk}}\).
\end{proof}

\begin{corollary}[Finite-range hopping and finite-strip boundaries]
\label{cor:finite-range}
Suppose \(E_F\in\R\) lies in a common spectral gap of \(H^{(m)}(k_x,k_y)\) in
\eqref{eq:finite-bloch}. Then
\[
  \SF\bigl(\widehat{H}_+^{(m)}(\cdot)-E_F\bigr) = C_{\mathrm{bulk}},
\]
and the supercell determinant section satisfies the spectrum, multiplicity
and local index statements of Theorem~\ref{thm:main}\textup{(b) and (c)}.
\end{corollary}
\begin{proof}
Apply Theorem~\ref{thm:main} to \(\widehat H_{+,\mathrm{sc}}\).
Lemma~\ref{lem:folding-pullback} identifies its bulk Chern number.
The fixed unitary \(\widehat{\mathscr P}_{m'}\) preserves the spectrum,
eigenvalue multiplicities and all spectral flow counts, including the
local ones.
\end{proof}

\subsection{Continuous symbols and compact boundaries}
Beyond finite-range models, we consider translation-invariant bulk Hamiltonians
with possibly infinite-range hopping whose bulk symbols are continuous,
\(H\in C(\BZ;\Herm(N))\). This includes, for instance, models with summable
hopping amplitudes as in Remark~\ref{rem:wiener}. We use the half-space
truncation \(\widehat{H}_+^{\mathrm{D}}[H](k_x)\) defined in
Section~\ref{sec:prelim}. Supercell grouping is an exact unitary change of
variables, but it requires finite hopping range and a finite-width boundary
term; it therefore cannot reduce a general continuous symbol or an arbitrary
compact boundary perturbation \(\widehat{B}(k_x)\) to nearest-neighbor form.
Instead, we approximate \(H\) uniformly by finite-range Hermitian trigonometric
polynomials \(H^{(m)}\) within half the bulk gap. Although individual edge
states may shift along the resulting gapped homotopy, both global topological
invariants (the bulk Chern number and the spectral flow) remain constant.
Thus, even when a direct determinant calculation is impractical, the combination
of finite-range approximation and homotopy invariance yields the following
extension of Corollary~\ref{cor:finite-range}.

\begin{corollary}[Continuous symbols]
\label{cor:infinite-range}
Let \(H\in C(\BZ;\Herm(N))\) be a continuous bulk symbol with a common gap at
\(E_F\). Let \(\widehat{H}_+^{\mathrm{D}}[H](k_x)\) denote its half-space
truncation with hard-wall boundary condition and let \(\widehat B(k_x)\) be a
norm-continuous periodic family of compact self-adjoint operators. Then
\begin{equation}
  \SF\bigl(\widehat{H}_+^{\mathrm{D}}[H](\cdot)+\widehat B(\cdot)-E_F\bigr)
  = C_{\mathrm{bulk}}(H).
  \label{eq:infinite-range-bec}
\end{equation}
\end{corollary}
\begin{proof}
Let \(\delta=\operatorname{dist}(E_F,\Sigma_{\mathrm{bulk}})>0\).
By uniform trigonometric approximation in both variables, followed by
Hermitian symmetrization, choose a Hermitian trigonometric polynomial
\(H^{(m)}\) with \(\|H^{(m)}-H\|_\infty<\delta/2\). Here and below,
\(\|H\|_{\infty}=\sup_{(k_x,k_y)\in\BZ}\left\Vert H(k_x,k_y)\right\Vert\)
denotes the uniform norm induced by the pointwise matrix operator norm.
Consider
\[
  H_u=(1-u)H^{(m)}+uH,\qquad
  \widehat A_u=\widehat{H}_+^{\mathrm{D}}[H_u]+u\widehat B,\qquad 0\le u\le 1.
\]
According to Weyl's eigenvalue perturbation inequality
\cite[Corollary~III.2.6]{Bhatia1997}, the eigenvalues of \(H_u(\boldsymbol{k})\) and \(H(\boldsymbol{k})\),
arranged in nondecreasing order, satisfy
\[
  \max_{1\le j\le N}\bigl|\lambda_j(H_u(\boldsymbol{k}))-\lambda_j(H(\boldsymbol{k}))\bigr|
  \le \|H_u(\boldsymbol{k})-H(\boldsymbol{k})\|
  \le \|H_u-H\|_\infty
\]
for all \(\boldsymbol{k}=(k_x,k_y)\in\BZ\) and \(u\in[0,1]\).
Since \(|\lambda_j(H(\boldsymbol{k}))-E_F|\ge\delta\) for every \(j\) and \(\boldsymbol{k}\), it follows that
\[
  \operatorname{dist}\bigl(E_F,\spec H_u(\boldsymbol{k})\bigr)
  \ge \delta-\|H_u-H\|_\infty
  = \delta-(1-u)\|H^{(m)}-H\|_\infty
  > \frac{\delta}{2}.
\]
Thus \((E_F-\delta/2,E_F+\delta/2)\) remains a common bulk gap throughout the homotopy.

The occupied projections therefore form a continuous homotopy by the Riesz
projection formula. For smooth bulk symbols, the homotopy invariance of the
bulk Chern number follows directly from Proposition~\ref{prop:linear-pencil}(iii)
applied to the energy pencil and Lemma~\ref{lem:PW}(iv). The same conclusion
extends to continuous symbols by uniform smooth approximation preserving the
bulk gap, together with the definition of the Chern number for continuous
projections in Section~\ref{subsec:conventions}.

Because truncation to \(\ell^2(\Z_+;\C^N)\)
does not increase the operator norm, we obtain
\[
  \|\widehat{H}_+^{\mathrm{D}}[H](k_x)-\widehat{H}_+^{\mathrm{D}}[H](k_x')\|
  \le \sup_{k_y\in\T}\|H(k_x,k_y)-H(k_x',k_y)\|
  \longrightarrow 0 \qquad (k_x'\to k_x)
\]
by uniform continuity of \(H\). The same estimate for \(H_u\) gives
joint norm continuity of \(\widehat A_u(k_x)\) in \((u,k_x)\), and
Proposition~\ref{prop:ess-spec} gives a common essential gap.
Its spectral flow is constant as well. Corollary~\ref{cor:finite-range}
identifies the two integers at \(u=0\), hence also at \(u=1\).
\end{proof}

\begin{remark}[Examples of \(C^0\) and \(C^1\) symbols]
\label{rem:wiener}
For the lattice model with continuous \(k_x\)-periodic coefficients, the series
\begin{equation}
  H(k_x,k_y)=H_0(k_x)+\sum_{\ell=1}^{\infty}
  \bigl(V_\ell(k_x)e^{-i\ell k_y}+V_\ell(k_x)^\dagger e^{i\ell k_y}\bigr)
  \label{eq:inf-bloch}
\end{equation}
defines a continuous bulk symbol \(H\in C(\BZ;\Herm(N))\) under the absolute
summability condition \(\sum_{\ell\ge1}\|V_\ell\|_\infty<\infty\). If
\begin{equation}
  H_0,V_\ell\in C^1(\T;\C^{N\times N})\quad(\ell\ge1),\qquad
  \sum_{\ell=1}^{\infty}\bigl((1+\ell)\|V_\ell\|_\infty+
  \|\partial_{k_x}V_\ell\|_\infty\bigr)<\infty,
  \label{eq:summable-c1}
\end{equation}
then the sum in~\eqref{eq:inf-bloch} is a \(C^1\) bulk symbol
\(H\in C^1(\BZ;\Herm(N))\).
For such a \(C^1\) symbol with a gap at \(E_F\), the integral in
\eqref{eq:chern-def} gives the bulk Chern number.
\end{remark}

\section{Bulk--Interface Correspondence}
\label{sec:interface}

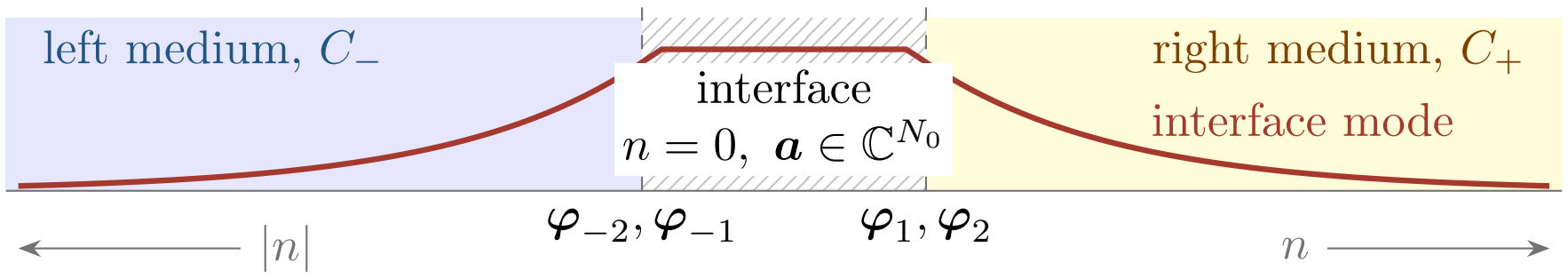
\begin{figure}[htbp]
\centering
\begin{tikzpicture}[>=Stealth,font=\small,x=0.92cm,y=0.78cm]
  \fill[paleblue] (-6.3,0) rectangle (-1.15,1.65);
  \fill[pattern=north east lines,pattern color=gray!45] (-1.15,0) rectangle (1.15,1.65);
  \fill[palegold] (1.15,0) rectangle (6.3,1.65);
  \draw[muted] (-6.3,0)--(6.3,0);
  \draw[dashed,muted] (-1.15,0)--(-1.15,1.75);
  \draw[dashed,muted] (1.15,0)--(1.15,1.75);
  \draw[boundaryred,very thick,domain=-6.2:6.2,samples=120]
    plot (\x,{1.35*exp(-0.65*max(abs(\x)-1.0,0))});
  \node[stableblue,anchor=west] at (-6.15,1.32) {left medium, \(C_-\)};
  \node[orange!50!black,anchor=east] at (6.15,1.32) {right medium, \(C_+\)};
  \node[align=center,fill=white,inner sep=1.5pt] at (0,0.68)
    {interface\\\(n=0,\ \boldsymbol{a}\in\C^{N_0}\)};
  \node[below] at (-1.15,0) {\(\boldsymbol{\varphi}_{-2},\boldsymbol{\varphi}_{-1}\)};
  \node[below] at (1.15,0) {\(\boldsymbol{\varphi}_1,\boldsymbol{\varphi}_2\)};
  \node[boundaryred] at (4.2,0.68) {interface mode};
  \draw[->,muted] (4.4,-0.55) node[left] {\(n\)} -- (6.2,-0.55);
  \draw[->,muted] (-4.4,-0.55) node[right] {\(|n|\)} -- (-6.2,-0.55);
\end{tikzpicture}

\caption{A localized mode at the interface between two bulk media.
Folding pairs the layers at \(-n\) and \(n\) for each \(n\ge 1\).
The amplitude \(\boldsymbol a\) at \(n=0\) is kept separately.}
\label{fig:interface}
\end{figure}

For an interface between two gapped media (Figure~\ref{fig:interface}), we
address both the net spectral flow across a common bulk gap and the local
characterization of the interface modes contributing to it. Decoupling the
two media determines the spectral flow for general compact self-adjoint
couplings (Corollary~\ref{cor:interface-sf}). To retain local spectral
information, we fold the two half-axes into a single half-space chain and
keep the interface space \(\C^{N_0}\) explicitly as a direct summand of the
augmented bundle rather than eliminating it by a Schur complement
(Theorem~\ref{thm:interface}).

Consider two gapped bulk media occupying the left half-axis \(n\le -1\) (with
\(N_-\) orbitals per layer) and the right half-axis \(n\ge 1\) (with \(N_+\)
orbitals per layer), joined across a finite-dimensional interface layer \(n=0\)
with \(N_0\ge 0\) orbitals. Write \(\Z_{<0}:=\{-1,-2,\dots\}\),
\(\Z_{>0}:=\Z_+\), and define the interface Hilbert space
\[
  \mathscr{H}_{\mathrm{int}}
  := \ell^2(\Z_{<0};\C^{N_-}) \oplus \C^{N_0} \oplus \ell^2(\Z_{>0};\C^{N_+}).
\]

\subsection{Spectral flow by decoupling}
Let \(H_\pm\in C(\BZ;\Herm(N_\pm))\) be the two bulk symbols, with
occupied Chern numbers \(C_\pm\) below a common gap containing \(E_F\).
Let \(\widehat H_-^{\mathrm D}(k_x)\) and \(\widehat H_+^{\mathrm D}(k_x)\)
be the half-space truncations with hard-wall boundary condition on the left
and right half-axes (with reflection \(n\mapsto -n\) putting
\(\widehat{H}_-^{\mathrm{D}}\) into half-space block Toeplitz form with
symbol \(H_-(k_x,-k_y)\)). For any
norm-continuous \(2\pi\)-periodic compact self-adjoint interface operator
\(\widehat{K}_{\mathrm{int}}(k_x)\) on \(\mathscr{H}_{\mathrm{int}}\), the
general interface Hamiltonian is
\begin{equation}
  \widehat{H}_{\mathrm{int}}(k_x)
  := \bigl(\widehat{H}_-^{\mathrm{D}}(k_x) \oplus 0_{N_0}
     \oplus \widehat{H}_+^{\mathrm{D}}(k_x)\bigr)
     + \widehat{K}_{\mathrm{int}}(k_x).
  \label{eq:interface-general-op}
\end{equation}
When \(N_0=0\), the middle summand \(\C^{N_0}\) (and \(0_{N_0}\)) is omitted.
By Proposition~\ref{prop:ess-spec} and \cite[Chapter~IV, Theorem~5.35]{Kato1995},
\begin{equation}
  \spec_{\mathrm{ess}}\widehat{H}_{\mathrm{int}}(k_x)
  = \Sigma_{\mathrm{bulk},-}(k_x) \cup \Sigma_{\mathrm{bulk},+}(k_x)
  = \bigcup_{k_y\in\T}\spec H_-(k_x,k_y)
    \cup \bigcup_{k_y\in\T}\spec H_+(k_x,k_y),
  \label{eq:interface-ess}
\end{equation}
so \(\widehat{H}_{\mathrm{int}}(k_x)-E_F\) is Fredholm.

\begin{corollary}[Bulk--interface spectral flow equality]
\label{cor:interface-sf}
For the interface operator \eqref{eq:interface-general-op} with the
above hypotheses,
\begin{equation}
  \SF\bigl(\widehat{H}_{\mathrm{int}}(\cdot)-E_F\bigr) = C_+ - C_-.
  \label{eq:interface-bec}
\end{equation}
\end{corollary}
\begin{proof}
Replacing \(\widehat K_{\mathrm{int}}\) by
\(u\widehat K_{\mathrm{int}}\), \(0\le u\le1\), preserves the essential
gap by \eqref{eq:interface-ess}. The constant finite-dimensional block
contributes zero spectral flow. Homotopy invariance and additivity give
\[
  \SF\bigl(\widehat{H}_{\mathrm{int}}(\cdot)-E_F\bigr)
  = \SF\bigl(\widehat{H}_-^{\mathrm{D}}(\cdot)-E_F\bigr)
    + \SF\bigl(\widehat{H}_+^{\mathrm{D}}(\cdot)-E_F\bigr).
\]
After relabeling \(n\mapsto -n\) on \(\Z_{<0}\),
\(\widehat{H}_-^{\mathrm{D}}(k_x)\) has Bloch symbol \(H_-(k_x,-k_y)\), whose
occupied Chern number is \(-C_-\) because \((k_x,k_y)\mapsto(k_x,-k_y)\) has
degree \(-1\) on \(\BZ\). Applying Corollary~\ref{cor:infinite-range}
to both half-axes proves \eqref{eq:interface-bec}.
\end{proof}

\subsection{Folding the coupled system}
Decoupling can move or remove individual gap eigenvalues. To locate
them, we specialize to smooth nearest-neighbor media coupled through
the interface layer and the two adjacent layers. This setting also covers smooth finite-range models joined across a finite
interface strip. We absorb the strip into the interface space
\(\C^{N_0}\) and apply the supercell grouping of
Section~\ref{sec:finite-range} to both half-axes, using a common supercell
width large enough to cover both hopping ranges and all layers coupled to the
strip.

Put \(N_{\mathrm{tot}}:=N_-+N_+\), and fold the two half-axes onto \(\Z_+\) via
the fixed unitary map
\(\widehat{\mathscr{P}}_{\mathrm{int}}:\mathscr{H}_{\mathrm{int}}
  \to\ell^2(\Z_+;\C^{N_{\mathrm{tot}}})\oplus\C^{N_0}\),
\(\widehat{\mathscr{P}}_{\mathrm{int}}\widetilde{\Psi}:=(\Psi,\boldsymbol{a})\),
where for \(\widetilde{\Psi}=(\boldsymbol{\varphi}_n)_{n\in\Z}\),
\[
  \boldsymbol{\psi}_n := \binom{\boldsymbol{\varphi}_{-n}}{\boldsymbol{\varphi}_n}
  \in \C^{N_{\mathrm{tot}}}
  \quad (n\ge 1),
  \qquad
  \boldsymbol{a} := \boldsymbol{\varphi}_0 \in \C^{N_0}.
\]

In the nearest-neighbor setting, let \(H_{0,\pm}(k_x)\in\Herm(N_\pm)\) and
\(V_\pm(k_x)\in\C^{N_\pm\times N_\pm}\) be smooth \(2\pi\)-periodic matrices,
with bulk Bloch Hamiltonians
\(H_\pm(k_x,k_y):=V_\pm(k_x)^\dagger e^{ik_y}+H_{0,\pm}(k_x)+V_\pm(k_x)e^{-ik_y}\)
having occupied bulk Chern numbers \(C_\pm\) below a common gap \(I\ni E_F\).
Define the folded block matrices
\[
  H_{0,\mathrm{tot}}(k_x)
  := \begin{pmatrix}H_{0,-}(k_x)&0\\0&H_{0,+}(k_x)\end{pmatrix},
  \qquad
  V_{\mathrm{tot}}(k_x)
  := \begin{pmatrix}V_-(k_x)^\dagger&0\\0&V_+(k_x)\end{pmatrix}.
\]
The adjoint \(V_-(k_x)^\dagger\) reflects outward propagation to the left as
\(n\to\infty\) (Figure~\ref{fig:interface}). Write
\(\widehat{H}_{\mathrm{tot}}^{\mathrm{D}}(k_x)\) for the hard-wall (\(B=0\))
half-space operator \eqref{eq:intro-halfspace} on
\(\ell^2(\Z_+;\C^{N_{\mathrm{tot}}})\) with coefficients
\((H_{0,\mathrm{tot}},V_{\mathrm{tot}})\), let \(\mathcal{I}_{\mathrm{tot},1}\)
be first-layer insertion into \(\ell^2(\Z_+;\C^{N_{\mathrm{tot}}})\), and
define the folded three-layer insertion
\(\mathcal{J}_{\mathrm{f}}:\C^{N_{\mathrm{tot}}}\oplus\C^{N_0}
  \to\ell^2(\Z_+;\C^{N_{\mathrm{tot}}})\oplus\C^{N_0}\)
by \(\mathcal{J}_{\mathrm{f}}(\boldsymbol{w}_1,\boldsymbol{w}_0)
  :=(\mathcal{I}_{\mathrm{tot},1}\boldsymbol{w}_1,\boldsymbol{w}_0)\).
Given any smooth \(2\pi\)-periodic Hermitian interface matrix
\(B_{\mathrm{int}}(k_x)\in\Herm(N_{\mathrm{tot}}+N_0)\) acting on
\((\boldsymbol{\varphi}_{-1},\boldsymbol{\varphi}_1,\boldsymbol{a})\), the
nearest-neighbor interface Hamiltonian \(\widehat{H}_{\mathrm{int}}(k_x)\) is
defined by
\begin{equation}
  \widehat{\mathscr{P}}_{\mathrm{int}}\widehat{H}_{\mathrm{int}}(k_x)
  \widehat{\mathscr{P}}_{\mathrm{int}}^{-1}
  = \bigl(\widehat{H}_{\mathrm{tot}}^{\mathrm{D}}(k_x)\oplus 0_{N_0}\bigr)
    + \mathcal{J}_{\mathrm{f}}\,B_{\mathrm{int}}(k_x)\,\mathcal{J}_{\mathrm{f}}^\dagger
  \label{eq:interface-folded-op}
\end{equation}
(with the \(\C^{N_0}\) summand omitted if \(N_0=0\)). Write the interface matrix in block form
\[
 B_{\mathrm{int}}=
 \begin{pmatrix}B_{\mathrm{edge}}&J_{\mathrm{int}}\\
 J_{\mathrm{int}}^\dagger&h_{\mathrm{int}}\end{pmatrix}.
\]
The block \(B_{\mathrm{edge}}(k_x)\in\Herm(N_{\mathrm{tot}})\) describes
modified boundary potentials and direct coupling terms between layers \(-1\)
and \(1\). The block \(J_{\mathrm{int}}(k_x)\in\C^{N_{\mathrm{tot}}\times N_0}\)
couples those layers to the interface layer \(n=0\), and
\(h_{\mathrm{int}}(k_x)\in\Herm(N_0)\) describes the onsite defect terms.

Since the interface term in \eqref{eq:interface-folded-op} has finite rank,
Corollary~\ref{cor:interface-sf} applies to \(\widehat{H}_{\mathrm{int}}\).

Fix
\(E_-<\min\bigl(E_F,\inf_{k_x\in\T}\inf\spec\widehat{H}_{\mathrm{int}}(k_x)\bigr)\),
let \(\Gamma_E\) be the counterclockwise circle with diameter \([E_-,E_F]\)
as in \eqref{eq:circle-contour}, and set \(\M:=\T_{k_x}\times\Gamma_E\). Let
\(\mathbb{S}_{\mathrm{tot}}(k_x,E,\lambda):=\lambda\mathbb{V}_{\mathrm{tot}}(k_x)-\mathbb{A}_{\mathrm{tot}}(k_x,E)\)
be the \(2N_{\mathrm{tot}}\times 2N_{\mathrm{tot}}\) companion pencil
\eqref{eq:intro-pencil} associated with \((H_{0,\mathrm{tot}},V_{\mathrm{tot}})\).
Its contour projection \(\Pi_{\mathrm{tot},<}(k_x,E)\) and fiber
\(\mathcal{V}_{\mathrm{tot},<}(k_x,E):=\Ran\Pi_{\mathrm{tot},<}(k_x,E)\) are
well-defined and holomorphic in \(E\) for all \((k_x,E)\in\T\times\C\) with
\(E\notin\spec_{\mathrm{ess}}\widehat{H}_{\mathrm{int}}(k_x)\). In particular,
they define a smooth rank-\(N_{\mathrm{tot}}\) bundle
\(\mathcal{V}_{\mathrm{tot},<}\to\M\).

\begin{proposition}[Folded stable bundle and Chern number]
\label{prop:interface-stable-chern}
The folded bundle \(\mathcal{V}_{\mathrm{tot},<}\) has constant rank
\(N_{\mathrm{tot}}\) and first Chern number
\[
  c_1(\mathcal{V}_{\mathrm{tot},<}) = C_+ - C_-.
\]
For \(E\notin\spec_{\mathrm{ess}}\widehat H_{\mathrm{int}}(k_x)\),
the reconstruction map \(U_{\mathrm{tot}}(k_x,E)\) takes the stable
fiber isomorphically onto the square-summable solutions of the folded
bulk difference equation for \(n\ge 2\). Its inverse evaluates the first two
folded layers. In local frames holomorphic in \(E\), the map is smooth in
\(k_x\) and holomorphic in \(E\).
\end{proposition}
\begin{proof}
The folded Bloch Hamiltonian is
\[
  H_{\mathrm{tot}}(k_x,k_y)
  = V_{\mathrm{tot}}(k_x)^\dagger e^{ik_y} + H_{0,\mathrm{tot}}(k_x)
    + V_{\mathrm{tot}}(k_x)e^{-ik_y}
  = H_-(k_x,-k_y)\oplus H_+(k_x,k_y).
\]
Let \(P_-\) and \(P_+\) denote the occupied projections of \(H_-\)
and \(H_+\), respectively. The folded occupied projection below \(E_F\) is
\(P_{\mathrm{tot}}(k_x,k_y)=P_-(k_x,-k_y)\oplus P_+(k_x,k_y)\), giving
\(c_1(\Ran P_{\mathrm{tot}})=-c_1(\Ran P_-)+c_1(\Ran P_+)=C_+-C_-\). By
\eqref{eq:interface-ess}, \(E_-\) lies below the folded bulk spectrum,
so we may use the same contour \(\Gamma_E\). Applying
Proposition~\ref{prop:stable-equals-bulk} to
\((H_{0,\mathrm{tot}},V_{\mathrm{tot}})\) proves all assertions.
\end{proof}

\subsection{The augmented determinant}
Eliminating the interface amplitude \(\boldsymbol a\in\C^{N_0}\) by a
Schur complement would require inverting \(EI_{N_0}-h_{\mathrm{int}}(k_x)\).
This matrix is singular at any energy of a mode supported
entirely on the interface strip. We therefore retain
\(\boldsymbol a\) and define the \emph{augmented stable bundle} over \(\M\) by
\[
  \mathcal{V}_{\mathrm{int},<}
  := \mathcal{V}_{\mathrm{tot},<}\oplus(\M\times\C^{N_0}),
  \qquad
  \rank\mathcal{V}_{\mathrm{int},<} = N_{\mathrm{tot}}+N_0,
\]
so \(c_1(\mathcal{V}_{\mathrm{int},<})=c_1(\mathcal{V}_{\mathrm{tot},<})=C_+-C_-\)
by \eqref{eq:chern-props}, with fiber
\(\mathcal{V}_{\mathrm{int},<}(k_x,E):=\mathcal{V}_{\mathrm{tot},<}(k_x,E)\oplus\C^{N_0}\)
for every \(E\notin\spec_{\mathrm{ess}}\widehat{H}_{\mathrm{int}}(k_x)\). Define
the augmented reconstruction map
\(U_{\mathrm{int}}(k_x,E):\mathcal{V}_{\mathrm{int},<}(k_x,E)\to\mathscr{H}_{\mathrm{int}}\)
by
\[
  U_{\mathrm{int}}(k_x,E)(\boldsymbol{v},\boldsymbol{a})
  := \widehat{\mathscr{P}}_{\mathrm{int}}^{-1}
     \bigl(U_{\mathrm{tot}}(k_x,E)\boldsymbol{v},\,\boldsymbol{a}\bigr).
\]
Set \(\mathcal{J}:=\widehat{\mathscr{P}}_{\mathrm{int}}^{-1}\mathcal{J}_{\mathrm{f}}:\C^{N_{\mathrm{tot}}}\oplus\C^{N_0}\to\mathscr{H}_{\mathrm{int}}\),
so that \(\mathcal{J}^\dagger\widetilde{\Psi}=(\boldsymbol{\psi}_1,\boldsymbol{a})^{\mathrm{T}}\)
extracts the amplitudes at \(n\in\{-1,0,1\}\). For
\(\boldsymbol{v}=(\boldsymbol{\psi}_2,\boldsymbol{\psi}_1)^{\mathrm{T}}\in\mathcal{V}_{\mathrm{tot},<}(k_x,E)\)
and \(\boldsymbol{a}\in\C^{N_0}\), set
\begin{equation}
  \mathcal{B}_{\mathrm{int},k_x,E}(\boldsymbol{v},\boldsymbol{a})
  := \begin{pmatrix}
       (E I_{N_{\mathrm{tot}}}-H_{0,\mathrm{tot}})\boldsymbol{\psi}_1
       - V_{\mathrm{tot}}\boldsymbol{\psi}_2\\
       E\boldsymbol{a}
     \end{pmatrix}
     - B_{\mathrm{int}}(k_x)\binom{\boldsymbol{\psi}_1}{\boldsymbol{a}}
  \in \C^{N_{\mathrm{tot}}}\oplus\C^{N_0},
  \label{eq:b-int}
\end{equation}
where \(H_{0,\mathrm{tot}}\) and \(V_{\mathrm{tot}}\) are evaluated at
\(k_x\). Reading \eqref{eq:interface-folded-op} against \eqref{eq:b-int} gives
the exact residual identity
\begin{equation}
  \bigl(\widehat{H}_{\mathrm{int}}(k_x)-E\bigr)
  U_{\mathrm{int}}(k_x,E)(\boldsymbol{v},\boldsymbol{a})
  = -\mathcal{J}\,\mathcal{B}_{\mathrm{int},k_x,E}(\boldsymbol{v},\boldsymbol{a}),
  \label{eq:int-residual}
\end{equation}
so \(U_{\mathrm{int}}(k_x,E)\) restricts to an isomorphism
\(\ker \mathcal{B}_{\mathrm{int},k_x,E}\xrightarrow{\cong}\ker(\widehat{H}_{\mathrm{int}}(k_x)-E)\).
Notice that pure interface modes (\(\boldsymbol{v}=0\), \(\boldsymbol{a}\neq 0\)
with \(B_{\mathrm{int}}\binom{0}{\boldsymbol{a}}=\binom{0}{E\boldsymbol{a}}\))
remain in \(\ker \mathcal{B}_{\mathrm{int},k_x,E}\). The top exterior power
\(s_{\mathrm{int}}:=\det \mathcal{B}_{\mathrm{int}}\) is a smooth global section of
\(\mathcal{L}_{\mathrm{int}}:=(\det\mathcal{V}_{\mathrm{int},<})^*\), with
\(c_1(\mathcal{L}_{\mathrm{int}})=-(C_+-C_-)\). In any local frame
\(\Phi_{\mathrm{int}}\) of \(\mathcal{V}_{\mathrm{int},<}\), set
\(\Theta_{\mathrm{int},\Phi_{\mathrm{int}}}:=\mathcal{B}_{\mathrm{int}}\Phi_{\mathrm{int}}\)
and \(\phi_{\mathrm{int},\Phi_{\mathrm{int}}}:=\det\Theta_{\mathrm{int},\Phi_{\mathrm{int}}}\).
This determinant allows us to compute the local spectral flow.

\noindent\emph{Injectivity of the interface trace.}
The trace \(\mathcal{J}^\dagger\widetilde\Psi=(\boldsymbol\psi_1,\boldsymbol a)^{\mathrm T}\)
is injective on every gap eigenspace. Indeed, if
\(\mathcal{J}^\dagger\widetilde\Psi=0\), the interface term
\(\mathcal{J}B_{\mathrm{int}}\mathcal{J}^\dagger\widetilde\Psi\) vanishes,
leaving a hard-wall eigenstate of the folded chain with vanishing first layer;
Lemma~\ref{lem:first-layer-injectivity} then forces \(\widetilde\Psi=0\).

\begin{theorem}[Interface spectrum and index]
\label{thm:interface}
For the smooth interface family \eqref{eq:interface-folded-op} with common
bulk gap \(I\ni E_F\), the augmented bundle has rank \(N_{\mathrm{tot}}+N_0\)
and
\[
  C_+-C_- = c_1(\mathcal V_{\mathrm{int},<})
    = \SF(\widehat H_{\mathrm{int}}(\cdot)-E_F).
\]
Its boundary section vanishes precisely on
\[
  Z(s_{\mathrm{int}})=
  \{(k_x,E_F): E_F\in\spec\widehat H_{\mathrm{int}}(k_x)\}.
\]
At fixed momentum, the vanishing order of its determinant in any
holomorphic frame at a real eigenvalue
\(E_0\in\R\setminus\spec_{\mathrm{ess}}\widehat H_{\mathrm{int}}(k_x)\)
equals the multiplicity of \(E_0\). At each isolated zero \(p_0=(k_0,E_F)\),
\[
  \ind_{p_0}(s_{\mathrm{int}})
  =-\SF_{\mathrm{loc}}(\widehat H_{\mathrm{int}}(\cdot)-E_F;k_0).
\]
In particular the index is \(-\sgn v_F\) at simple crossings.
\end{theorem}
\begin{proof}
The added trivial summand contributes \(N_0\) to the rank and zero to
the Chern number. Proposition~\ref{prop:interface-stable-chern} and
Corollary~\ref{cor:interface-sf} give the global equality.
The residual identity \eqref{eq:int-residual} identifies the zero set
because \(E_-\) lies below the interface spectrum.

In the proof of Lemma~\ref{lem:local-factorization}, take
\(W_{\Phi_{\mathrm{int}}}=U_{\mathrm{int}}\Phi_{\mathrm{int}}\),
\(\Theta_{\mathrm{int},\Phi_{\mathrm{int}}}=\mathcal{B}_{\mathrm{int}}\Phi_{\mathrm{int}}\),
and replace \(\mathcal{I}_1\) by \(\mathcal{J}\). Trace injectivity supplies the
independent rows \(\Xi^\dagger\mathcal{J}\), and \eqref{eq:int-residual}
supplies the projected identity. Thus \eqref{eq:local-factor} holds with
\(H_{\mathrm{eff}}\) the restriction of the coupled interface Hamiltonian to
the Riesz spectral subspace associated with \(E_0\). This gives the
multiplicity as in Theorem~\ref{thm:main}\textup{(b)} and the sign \(-\sgn v_F\) at simple crossings.

The interface trace is injective for every Hermitian interface matrix,
so the argument of Lemma~\ref{lem:sard-genericity} applies to perturbations
\(B_{\mathrm{int}}+Y\), \(Y\in\Herm(N_{\mathrm{tot}}+N_0)\), with
\(\mathcal{J}\) in place of \(\mathcal{I}_1\). The augmented stable bundle
is unchanged. The proof of Proposition~\ref{prop:interval-flow} therefore
applies to \(s_{\mathrm{int}}\). Taking an arc containing only the isolated
crossing \(k_0\) gives the local index formula.
\end{proof}

\section{QWZ Model Revisit}
\label{sec:qwz-example}

We revisit the hard-wall Qi--Wu--Zhang (QWZ) model~\cite{QiWuZhang2006} to illustrate
the methods developed in Sections~\ref{sec:pencil-chern} and~\ref{sec:boundary-proof}.
Our construction applies both to the original model, whose hopping matrix
is singular and has constant rank, and to the perturbation in
Section~\ref{subsec:qwz-rank-drop}, where the rank varies with \(k_x\).

\subsection{The bulk Chern number and the edge-state dispersion}
The two-band Bloch Hamiltonian is
\[
  H_{\mathrm{QWZ}}(k_x,k_y)
  := \sin k_x\,\sigma_1 + \sin k_y\,\sigma_2
     + (-1 + \cos k_x + \cos k_y)\,\sigma_3,
\]
where \(\sigma_1,\sigma_2,\sigma_3\) are the Pauli matrices. Setting
\(d_1(k_x):=\sin k_x\), \(d_2(k_y):=\sin k_y\), and
\(d_3(k_x):=-1+\cos k_x\), write
\(\boldsymbol{d}:=(d_1,d_2,d_3+\cos k_y)^{\mathrm T}\) and
\(\boldsymbol{\sigma}:=(\sigma_1,\sigma_2,\sigma_3)^{\mathrm T}\),
so \(H_{\mathrm{QWZ}}=\boldsymbol d\cdot\boldsymbol\sigma\). Its eigenvalues are
\(\pm\|\boldsymbol{d}(k_x,k_y)\|\), where
\[
  \|\boldsymbol{d}(k_x,k_y)\|^2
  = \sin^2 k_x + \sin^2 k_y + (-1+\cos k_x+\cos k_y)^2
  = 1 + 2(1-\cos k_x)(1-\cos k_y) \ge 1.
\]
Hence \(I=(-1,1)\) is a common bulk spectral gap around \(E_F=0\).
The occupied-band projection is
\(P=\frac{1}{2}(I_2-\hat{\boldsymbol{d}}\cdot\boldsymbol{\sigma})\)
with \(\hat{\boldsymbol{d}}:=\boldsymbol{d}/\|\boldsymbol{d}\|\).
The Chern number \(C_{\mathrm{bulk}}\) is then the degree of
\(\hat{\boldsymbol{d}}\colon\BZ\to S^2\),
\[
  C_{\mathrm{bulk}}
  = \frac{i}{2\pi}\int_{\BZ}\tr\bigl[P\,dP\wedge dP\bigr]
  = \frac{1}{4\pi}\int_{\BZ}\hat{\boldsymbol{d}}\cdot
    \bigl(\partial_{k_x}\hat{\boldsymbol{d}}\times\partial_{k_y}\hat{\boldsymbol{d}}\bigr)\,dk_x\,dk_y
  = +1.
\]

Under the basis change
\(i e^{-i\pi(\sigma_1+\sigma_3)/(2\sqrt{2})}=\frac{1}{\sqrt{2}}\begin{pmatrix}
1 & 1\\
1 & -1
\end{pmatrix}\),
we have
\((\sigma_{1},\sigma_{2},\sigma_{3})\mapsto(\sigma_{3},-\sigma_{2},\sigma_{1})\), transforming the Bloch Hamiltonian into the exact
nearest-neighbor form \eqref{eq:intro-bloch}:
\[
  H(k_x,k_y) = V^\dagger e^{ik_y} + H_0(k_x) + V e^{-ik_y},
  \quad
  H_0(k_x) = \begin{pmatrix}d_1(k_x)&d_3(k_x)\\ d_3(k_x)&-d_1(k_x)\end{pmatrix},
  \quad
  V = \begin{pmatrix}0&0\\1&0\end{pmatrix}.
\]
In these coordinates \(\boldsymbol e_+=(1,0)^{\mathrm T}\) and
\(\boldsymbol e_-=(0,1)^{\mathrm T}\). 

\begin{figure}[htbp]
\centering
\begin{tikzpicture}[x=1cm,y=1.38cm,font=\small,>=Stealth]
  \fill[paleblue!60] (-3,1) rectangle (9,1.25);
  \fill[paleblue!60] (-3,-1.25) rectangle (9,-1);
  \draw[muted,->] (-3.25,0)--(9.45,0) node[right] {\(k_x\)};
  \draw[muted,->] (0,-1.38)--(0,1.49) node[right] {\(E\)};
  \foreach \a/\b in {-3/{-\pi/2},3/{\pi/2},9/{3\pi/2}}{
    \draw[muted,densely dotted] (\a,-1.25)--(\a,1.25);
    \node[below] at (\a,-1.25) {\(\b\)};
  }
  \foreach \a/\b in {0/0,6/\pi}{\node[below] at (\a,-1.25) {\(\b\)};}
  \node[left] at (-3,1) {\(1\)};
  \node[left] at (-3,-1) {\(-1\)};
  \draw[stableblue,very thick,domain=-3:3,samples=65] plot (\x,{sin(30*\x)});
  \draw[black!70,thick,dashed,domain=3:9,samples=65] plot (\x,{sin(30*\x)});
  \foreach \a/\b in {-3/-1,3/1,9/-1}{\draw[stableblue,fill=white] (\a,\b) circle[radius=1.7pt];}
  \fill[boundaryred] (0,0) circle[radius=2.3pt];
  \draw[boundaryred,thick,fill=white] (6,0) circle[radius=2.4pt];
  \node[boundaryred,above left] at (0,0) {\(p_0\)};
  \node[boundaryred,above right] at (6,0) {\(p_\pi\)};
  \node[stableblue] at (1.95,-.58) {edge state};
  \node[black!70] at (7.35,.66) {growing solution};
\end{tikzpicture}
\caption{One period of \(E=\sin k_x\) in the bulk gap \((-1,1)\).
The shading marks energies outside the common gap.
The solid arc has an exponentially decaying profile. Its upward crossing at \(p_0=(0,0)\) has
index \(-1\). The dashed continuation fails the decay condition, and
\(p_\pi=(\pi,0)\) is absent from the zero set of the boundary section.}
\label{fig:qwz-branch}
\end{figure}
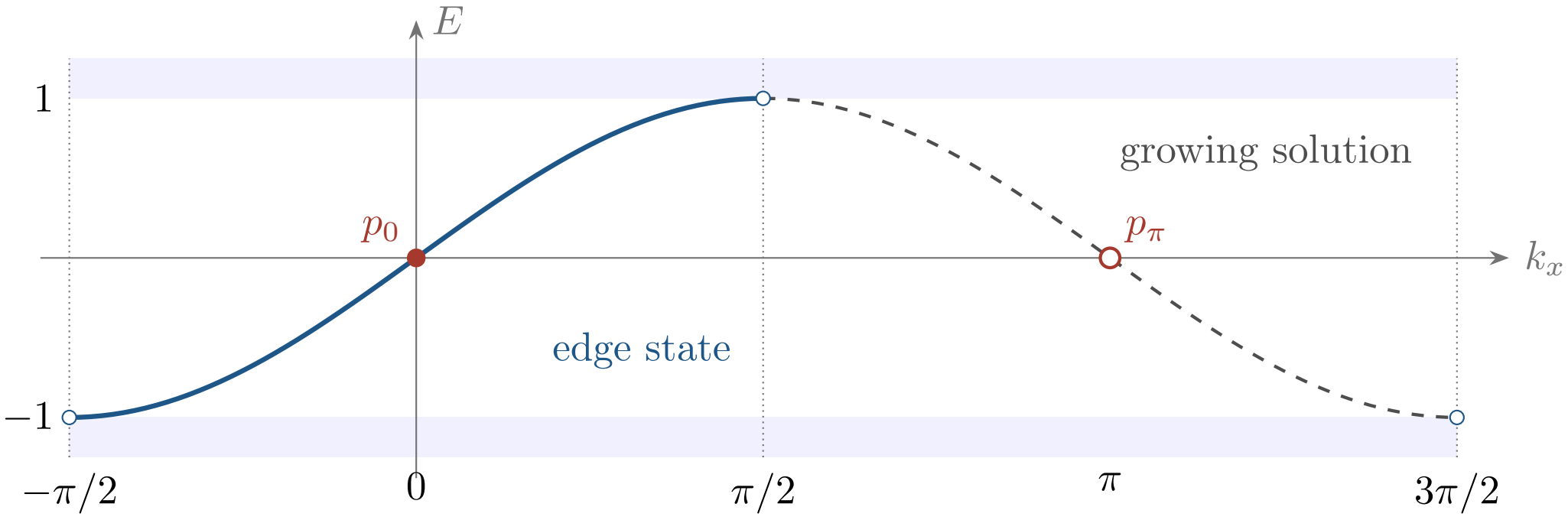

We consider the half-space operator
\(\widehat{H}_+(k_x)\) 
with the hard-wall condition \(B(k_x)=0\).
For \(\Psi=(\boldsymbol\psi_n)_{n\geq 1}\) with ansatz
\(\boldsymbol\psi_n=\zeta^{n-1}\boldsymbol e_+\), 
\(\widehat H_+(k_x)\Psi=E(k_x)\Psi\) gives \(E(k_x)=d_1(k_x)\) and
\(\zeta=-d_3(k_x)\). This gives the candidate edge-mode dispersion
\[
  E_{\mathrm{edge}}(k_x)=\sin k_x,\qquad
  \boldsymbol\psi_n=(1-\cos k_x)^{n-1}\boldsymbol e_+.
\]
This solution is square-summable exactly when \(\cos k_x>0\).
At \(k_x=0\) it is supported on the first layer, whereas at \(k_x=\pi\)
its amplitude doubles from one layer to the next
(Figure~\ref{fig:qwz-branch}). We will show that the state at \(k_x=0\) is the unique
zero-energy edge state up to scalar multiplication when \(E_F=0\).

\Needspace{11\baselineskip}
\subsection{Local frames for the stable bundle}
\label{subsec:qwz-frames}

By Proposition~\ref{prop:stable-equals-bulk}, the initial pairs of all decaying
solutions of the bulk difference equation \eqref{eq:bulk-rec} form the two-dimensional
subspace \(\mathcal V_<(p)=\Ran\Pi_<(p)\).
We choose \(E_-=-5\) and take \(\Gamma_E\) to be
the circle \eqref{eq:circle-contour} with diameter \([-5,0]\)
(\(c=-5/2\), \(R=5/2\)). This choice of \(E_-\) satisfies \eqref{eq:E-minus}.
Indeed, \(\|H_0(k_x)\|=\sqrt{d_1(k_x)^2+d_3(k_x)^2}
=\sqrt{2(1-\cos k_x)}\le 2\) and \(\|V\|=1\), so
\(\|\widehat{H}_+(k_x)\|\le\|H_0(k_x)\|+2\|V\|\le 4\) and hence
\(\spec\widehat{H}_+(k_x)\subset[-4,4]\).

Since \(V=\boldsymbol{e}_-\boldsymbol{e}_+^\dagger\) has \emph{constant rank one},
the ordinary transfer matrix \(T=\mathbb{V}^{-1}\mathbb{A}\) is undefined
for every \(k_x\in\T\). We therefore use the matrix pencil \eqref{eq:intro-pencil}.
For \(p=(k_x,E)\in\M\), the Schur factorization \eqref{eq:pencil-schur} gives
\[
  Q(\lambda)=
  \begin{pmatrix}
    (d_1-E)\lambda & 1+d_3\lambda\\
    \lambda(\lambda+d_3)&-(E+d_1)\lambda
  \end{pmatrix},
  \qquad
  \det\mathbb S(p,\lambda)=\det Q(\lambda)=-\lambda D_p(\lambda),
\]
where \(D_p(\lambda)=d_3\lambda^2+(1+d_1^2+d_3^2-E^2)\lambda+d_3\).
By Propositions~\ref{prop:linear-pencil}\textup{(i)} and~\ref{prop:stable-equals-bulk},
\(\wind_{|\lambda|=1}\det\mathbb S(p,\lambda)=\rank\Pi_<(p)=2\), so \(D_p\) has
winding number one and, by the argument principle, a single simple root
\(\lambda_<(k_x,E)\) in the unit disk.
It depends smoothly on \(k_x\) and locally holomorphically on \(E\).
The residue theorem (together with the substitution \(\lambda\mapsto\lambda^{-1}\),
using \(D_p(\lambda^{-1})=\lambda^{-2}D_p(\lambda)\), for \(n=-1\)) gives
\[
  \frac{1}{2\pi i}\oint_{|\lambda|=1}
  \frac{\lambda^n}{D_p(\lambda)}\,d\lambda
  =\frac{\lambda_<^{|n|}}{D_p'(\lambda_<)},\qquad n=-1,0,1.
\]

We use these integrals to compute \(\Pi_<(p)\) explicitly. 
The generalized eigenvalues inside the unit disk are \(0\) and \(\lambda_<\).
Inverting the factors in \eqref{eq:pencil-schur} gives
\[
  \mathbb S^{-1}\mathbb V=
  \begin{pmatrix}
    \lambda Q^{-1}V & -Q^{-1}V^\dagger\\
    Q^{-1}V & \lambda^{-1}(I_2-Q^{-1}V^\dagger)
  \end{pmatrix}.
\]
Set \(q=E^2-d_1^2-d_3^2-1-d_3\lambda_<\).
We substitute the block matrix above into \eqref{eq:intro-proj} and
evaluate the contour integral entry by entry to obtain
\[
  \Pi_<(p)=\frac{1}{D_p'(\lambda_<)}
  \begin{pmatrix}
    1+d_3\lambda_< & 0 & 0 & -(E+d_1)\\
    (E-d_1)\lambda_< & 0 & 0 & -(\lambda_<+d_3)\\
    \lambda_<+d_3 & 0 & D_p'(\lambda_<) & -(E+d_1)\lambda_<\\
    E-d_1 & 0 & 0 & -1-q
  \end{pmatrix}.
\]

We now construct local frames for \(\mathcal V_<\).
The columns of \(\Pi_<(p)\) span the two-dimensional fiber \(\mathcal V_<(p)\).
The third column \(\boldsymbol v_1=(0,0,1,0)^{\mathrm T}\) satisfies
\(\Pi_<(p)\boldsymbol v_1=\boldsymbol v_1\) for every \(p\), so we take it
as the first frame vector. To find a second vector, we subtract suitable
multiples of \(\boldsymbol v_1\) from the first and fourth columns to clear
their third entries. Rescaling the resulting columns gives
\[
  \boldsymbol v_2=
  (1+d_3\lambda_<,(E-d_1)\lambda_<,0,E-d_1)^{\mathrm T},
  \qquad
  \boldsymbol w_2=
  \left(\frac{E+d_1}{1+q},\lambda_<,0,1\right)^{\mathrm T}.
\]
These vectors give two local frames
\[
  \begin{aligned}
    \Phi  &=(\boldsymbol v_1,\boldsymbol v_2)
      &&\text{on } \mathcal{O}_1=\{p\in\M:1+d_3\lambda_<\ne0\},\\
    \Phi' &=(\boldsymbol v_1,\boldsymbol w_2)
      &&\text{on } \mathcal{O}_2=\{p\in\M:1+q\ne0\}.
  \end{aligned}
\]
The equation \(D_p(\lambda_<)=0\) implies \(\lambda_<q=d_3\).
If \(1+q=0\), then \(1+d_3\lambda_<=1-\lambda_<^2\ne0\) since \(|\lambda_<|<1\).
Thus the two factors cannot vanish simultaneously, and \(\mathcal{O}_1\cup\mathcal{O}_2=\M\).
On \(\mathcal{O}_1\cap\mathcal{O}_2\), the identity \((1+d_3\lambda_<)(1+q)=E^2-d_1^2\)
gives \(\boldsymbol v_2=(E-d_1)\boldsymbol w_2\).

In particular, \(\boldsymbol v_1\wedge\boldsymbol v_2\) is a smooth global
section of \(\det\mathcal V_<\) whose zeros occur precisely where
\(\boldsymbol v_2=0\), i.e., where both \(E=d_1=\sin k_x\) and
\(1+d_3\lambda_<=0\). Since \(\Gamma_E\cap[-1,1]=\{0\}\), the unique zero on
\(\M\) is \(p_\pi=(\pi,0)\in\mathcal{O}_2\) (where \(d_3=-2\) and
\(\lambda_<=1/2\)). In the local frame \(\Phi'\) near \(p_\pi\), its
coefficient is \(E-d_1=(k_x-\pi)+iRt+O((k_x-\pi)^2+t^2)\), which has index
\(+1\) by \eqref{eq:regular-index}; hence \eqref{eq:chern-props} and
\eqref{eq:poincare-hopf} yield \(c_1(\mathcal V_<)=+1=C_{\mathrm{bulk}}\).

\subsection{The zero of the boundary section}
\label{subsec:qwz-zero}

Applying the hard-wall boundary map \((-V,EI_2-H_0)\) to the two frames gives
\[
  \Theta_\Phi=
  \begin{pmatrix}
    E-d_1 & -d_3(E-d_1)\\
    -d_3 & q+d_3^2
  \end{pmatrix},
  \qquad
  \Theta_{\Phi'}=
  \begin{pmatrix}
    E-d_1 & -d_3\\
    -d_3 & \dfrac{(E+d_1)q}{1+q}
  \end{pmatrix}.
\]
Thus \(\phi_\Phi=(E-d_1)q\) on \(\mathcal{O}_1\) and \(\phi_{\Phi'}=q\) on \(\mathcal{O}_2\).
The factor \(q\) never vanishes, since \(\lambda_<q=d_3\) and
\(q=E^2-1\ne0\) when \(d_3=0\). Hence \(s(p)=0\) if and only if
\(p\in\mathcal{O}_1\) and \(E=\sin k_x\).

Since \(\Gamma_E\cap[-1,1]=\{0\}\), it suffices to solve
\(\phi_\Phi(k_x,0)=0\) on \(\mathcal{O}_1\).
The unique solution is therefore \(k_x=0\), and \(Z(s)=\{p_0\}\),
whereas \(\phi_{\Phi'}(p_\pi)=-4\).
At \(p_0\), \((\lambda_<,q)=(0,-1)\) and \(\Theta_\Phi(p_0)=\diag(0,-1)\).
Its kernel is spanned by \((1,0)^{\mathrm T}\), which \(\Phi(p_0)\) maps to
\(\boldsymbol v_1\).
Since \(E'(0)=iR\), we have \((d\phi_\Phi)_{p_0}=dk_x-iR\,dt\).
The branch \(E=\sin k_x\) crosses upward with \(v_F=1\), so
\(\ind_{p_0}(s)=-1=-\sgn v_F\) and
\(\SF(\widehat H_+(\cdot)-E_F)=+1=C_{\mathrm{bulk}}\).
In fact, for any Fermi level \(E_F\in(-1,1)\) (taking \(\Gamma_E\) with right
endpoint \(E_F\)), the unique zero of \(s\) is the point
\((k_x,E_F)\in\mathcal{O}_1\) satisfying \(\sin k_x=E_F\) (equivalently,
\(\cos k_x>0\)).

Moreover, at \(E=0\), the reconstruction map \(U\) sends \(\boldsymbol v_1\) to
\((\boldsymbol e_+,0,0,\ldots)\) at both points.
It sends \(\boldsymbol v_2(p_0)\) to \((0,\boldsymbol e_+,0,\ldots)\)
and \(\boldsymbol w_2(p_\pi)\) to \((2^{1-n}\boldsymbol e_-)_{n\ge1}\).
Hence \((\boldsymbol e_+,0,0,\ldots)\) is the unique zero-energy edge state
(up to scalar multiples).

\begin{remark}[Zero index, two edge states]
The vanishing of the spectral flow does not imply the absence of edge states.
For \(\widehat H_+(k_x)\oplus\widehat H_+(\rho k_x)\),
\(\rho=\pm1\), the boundary determinant in a direct-sum frame \(\Phi\)
near \(p_0\) is a nonvanishing factor times
\[
  (E-\sin k_x)(E-\rho\sin k_x).
\]
For \(\rho=-1\), the two branches cross zero in opposite directions.
Though both the spectral flow and the local index vanish, the double
zero of \(\det\Theta_\Phi(0,E)\) at \(E=0\) reveals the twofold
degeneracy of the zero-energy edge mode.
Our secular equation \(\det\Theta_\Phi(k_x,E)=0\) thus gives an exact
count of edge states that spectral flow alone cannot provide.
At fixed \(k_x\), the multiplicity of each root in \(E\) is precisely
the number of linearly independent edge states at that energy
(Theorem~\ref{thm:main}\textup{(b)}).
\end{remark}

\subsection{A version with non-constant hopping rank}
\label{subsec:qwz-rank-drop}

We perturb the QWZ model so that the hopping matrix no longer has constant rank.
When \(E_F=0\), the rank drops from two to
one at the edge crossing point \(p_0\). Keeping \(H_0(k_x)\), the hard wall and
\(E_F=0\) fixed, we replace \(V\) by
\[
  V_\varepsilon(k_x)=\begin{pmatrix}0&\delta_\varepsilon\\1&0\end{pmatrix},
  \qquad \delta_\varepsilon=\varepsilon\sin k_x,\qquad 0<\varepsilon<1/4,
\]
and denote the perturbed objects by the subscript \(\varepsilon\).
The rank of \(V_\varepsilon(k_x)\) is two except at \(k_x=0,\pi\), where \(V_\varepsilon=V\).
Since \(\|H_\varepsilon(k_x,k_y)-H(k_x,k_y)\|=|\delta_\varepsilon|<1/4\),
the bulk gap \((-1/2,1/2)\) stays open and \(C_{\mathrm{bulk}}=+1\).
We retain \(E_-=-5\) since \(\|V_\varepsilon\|=1\).

As \(k_x\to0\), the ordinary transfer matrix diverges with
\(\|T_\varepsilon\|\asymp|\delta_\varepsilon|^{-1}\).
For fixed \(E\in\Gamma_E\), the stable roots \(0\) and \(\lambda_<(k_x,E)\)
in Section~\ref{subsec:qwz-frames} are both smooth in \(k_x\), even at
\(k_x=0\) where they coincide. Under the perturbation, the fiber of the stable
bundle, \(\mathcal{V}_{\varepsilon,<}(k_x,E)\), still varies smoothly with
\((k_x,E)\), but the two roots are no longer smooth functions of \(k_x\) at
\(k_x=0\); specifically,
\[
  \lambda_\pm\sim\pm\mu,\qquad
  \mu:=\left(\frac{\varepsilon\sin k_x}{E^2-1}\right)^{1/2},
\]
where \((r e^{i\theta})^{1/2}:=\sqrt r\,e^{i\theta/2}\) for \(-\pi<\theta\le\pi\).
Indeed, direct expansion gives
\[
  -\det Q_\varepsilon(\lambda)
  = (d_1^2-E^2)\lambda^2
    + (1+d_3\lambda+\delta_\varepsilon\lambda^2)
      (\delta_\varepsilon+d_3\lambda+\lambda^2),
\]
and since \(d_3=O(k_x^2)\), we have
\(-\det Q_\varepsilon(\mu z)/\delta_\varepsilon\to 1-z^2\)
locally uniformly in \(z\). Rouch\'e's theorem gives one root near each of \(z=\pm1\).

The pencil remains invertible on \(|\lambda|=1\),
so the contour projection \(\Pi_{\varepsilon,<}\) in \eqref{eq:intro-proj}
is smooth of constant rank two even where the rank of \(V_\varepsilon(k_x)\) drops.
Since \(V_\varepsilon(0)=V\), we have \(\Pi_{\varepsilon,<}(p_0)=\Pi_<(p_0)\),
so we obtain a smooth local frame directly from \(\Phi(p_0)\) in
Section~\ref{subsec:qwz-frames}:
\[
  \Phi_\varepsilon(p):=\Pi_{\varepsilon,<}(p)\Phi(p_0),
  \qquad \Phi_\varepsilon(p_0)=\Phi(p_0).
\]
As in Section~\ref{subsec:qwz-zero},
\(\Theta_{\Phi_\varepsilon}(p_0)=\diag(0,-1)\), so only the upper left
entry contributes to the differential of the determinant.
The first row of \((-V_\varepsilon,EI_2-H_0)\) vanishes at \(p_0\),
so the derivative of the frame does not contribute. Differentiating the boundary
map on \(\boldsymbol v_1=(0,0,1,0)^{\mathrm T}\) gives
\[
  (d\phi_{\Phi_\varepsilon})_{p_0}=-d(E-d_1)|_{p_0}
  =dk_x-iR\,dt,\qquad \ind_{p_0}(s_\varepsilon)=-1.
\]
The zero mode \((\boldsymbol e_+,0,0,\ldots)\) is supported on the first
layer, so the hopping derivative does not contribute to \eqref{eq:hf}.
Thus \(v_F=\boldsymbol e_+^\dagger H_0'(0)\boldsymbol e_+=1\),
and the crossing remains simple.

To see that this is the only crossing, write
\(\widehat H_{+,\varepsilon}=\sin k_x\,\Sigma_3+M_\varepsilon\),
where \(\Sigma_3=I_{\ell^2(\Z_+)}\otimes\sigma_3\).
The off-diagonal part \(M_\varepsilon\) anticommutes with \(\Sigma_3\), so
\[
  \widehat H_{+,\varepsilon}^2
  =\sin^2 k_x\,I+M_\varepsilon^2\ge\sin^2 k_x\,I.
\]
Zero energy is therefore possible only at \(k_x=0,\pi\), where the
half-space operator is unchanged. Section~\ref{subsec:qwz-zero} then gives
\(Z(s_\varepsilon)=\{p_0\}\). Hence
\(\SF(\widehat H_{+,\varepsilon}(\cdot)-E_F)=+1=C_{\mathrm{bulk}}\).

\begin{remark}[Geometry of the contour projection]
The square-root singularity at \(k_x=0\) appears when we track the decay
factors \(\lambda_\pm\) and their eigenspaces individually, so the individual
roots and generalized eigenvectors exhibit square-root branching in \((k_x,E)\).
The projection from the contour integral
\(\Pi_{\varepsilon,<}\) selects the entire stable subspace without choosing
a branch, preserving its smooth dependence with respect to \((k_x,E)\).
\end{remark}

\Needspace{18\baselineskip}
\section{Concluding Remarks}
\label{sec:concluding}

For finite-range lattice models, the bulk difference equation determines a bundle
of decaying solutions, and the boundary condition determines a section
of its dual determinant line. The two objects carry complementary information:
the bundle fixes the net spectral flow, whereas the section determines the
entire crossing set and the multiplicity of \(E_F\) at each crossing. At an interface
the additional amplitudes form a trivial summand, so they can change
the spectrum while leaving the Chern number unchanged.

The global equality of spectral flow and bulk Chern number extends by uniform
approximation to continuous bulk symbols with compact self-adjoint boundary
perturbations (Corollary~\ref{cor:infinite-range}). Because this homotopy
argument does not preserve individual edge eigenvalues, however, it does not
yield a finite-dimensional boundary determinant or the local multiplicity and
index formulas for a general continuous symbol.

Within the periodic setting, several natural extensions of our geometric
framework remain open. For symmetry-protected phases such as topological
crystalline insulators~\cite{ChiuYaoRyu2013} and time-reversal-invariant
insulators~\cite{KaneMele2005}, the symmetry action would need to be retained
on \(\mathcal V_<\) and \(\mathcal L\) to extract equivariant or \(\Z_2\)
invariants. Similarly, time-periodic Floquet insulators provide a periodic
setting in which the quasi-energy circle replaces the real energy axis. Finally,
in higher-dimensional periodic models, the boundary matrix \(\Theta_\Phi\) and
its kernels along edge-band loci may carry higher characteristic classes, such
as Chern characters or Chern--Simons invariants, beyond the scalar dispersion
relation \(\det\Theta_\Phi=0\), offering a possible route to extending the
present geometric framework to higher-dimensional Chern insulators.

\section*{Declaration of AI Usage}
During the preparation of this manuscript, the authors used GPT-6.3 Astra to
check, revise, and simplify the original proofs, and Gemini~4 Neon to polish
the writing, assist with the literature review, and prepare the TikZ diagrams.
The authors reviewed and verified all mathematical arguments, diagrams,
references, and text and take full responsibility for the content of the paper.


\end{document}